\documentclass[aps, prl, reprint, twocolumn, superscriptaddress,
    longbibliography, floatfix, showkeys,nofootinbib]{revtex4-2}

\usepackage{amsthm,amsmath,mathtools,latexsym,amssymb,verbatim,enumerate,graphicx}
\usepackage{hyperref}
\usepackage{color}
\usepackage{dsfont}
\usepackage{subeqnarray}

\usepackage{lettrine}

\usepackage{ae,aecompl}

\usepackage{moresize}
\usepackage{mathtools,mathrsfs,bbding}
\usepackage{microtype}
\usepackage{chngcntr}
\usepackage{geometry}
\usepackage[T1]{fontenc}
\usepackage[utf8]{inputenc}

\usepackage{times,txfonts}

\usepackage{tikz}
\usepackage[european]{circuitikz}

\usepackage[shortlabels]{enumitem}
\setlist{noitemsep}
\usepackage{multirow}
\usepackage{lettrine}
\usepackage{xcolor}
\usepackage{booktabs}

\usepackage{nicefrac}
\usepackage{ragged2e}
\usepackage{enumitem}
\usepackage{blindtext}

\usepackage[most]{tcolorbox}

\newtcolorbox[
  auto counter
]{resultbox}[2][]{
  colback=gray!8,
  colframe=midnightblue,
  colbacktitle=midnightblue,
  coltitle=white,
  fonttitle=\bfseries,
  title=Result: #2,
  enhanced,
  boxsep=2pt,
  left=2pt,
  right=2pt,
  top=2pt,
  bottom=2pt,
  #1
}

\DeclareMathAlphabet{\mathcal}{OMS}{cmsy}{m}{n}

\usetikzlibrary{arrows.meta,positioning}

\usetikzlibrary{calc}

\pgfdeclarelayer{nodelayer}
\pgfdeclarelayer{edgelayer}
\pgfsetlayers{edgelayer,nodelayer,main}

\tikzset{
none/.style={inner sep=0pt,outer sep=0pt},
map/.style={draw,minimum width=1.8cm,minimum height=1cm},
large map/.style={draw,minimum width=2.6cm,minimum height=1.2cm},
upground/.style={ground}
}

\definecolor{darkblue}{rgb}{0.0, 0.0, 0.35}
\definecolor{midnightblue}{rgb}{0.1378,0.3784,0.4838}
\definecolor{midnightbluedarker}{rgb}{0.0378,0.2784,0.3838}
\definecolor{grayblue}{rgb}{0.3235, 0.3784, 0.4333}
\definecolor{graypink}{rgb}{0.75, 0.35, 0.25}
\definecolor{darkgreen}{rgb}{0.0, 0.25, 0.0}
\definecolor{darkpurple}{rgb}{0.3, 0.0, 0.25}
\definecolor{darkorange}{rgb}{1.0, 0.65, 0.0}
\definecolor{darkred}{rgb}{0.5, 0.0, 0.0}
\definecolor{verylightgray}{rgb}{0.95, 0.95, 0.95}
\definecolor{gray75}{gray}{0.3}

\hypersetup{colorlinks=true, citecolor=midnightbluedarker, linkcolor=midnightbluedarker, urlcolor=midnightbluedarker}

\definecolor{orcidlogocol}{HTML}{A6CE39}
\tikzset{
  orcidlogo/.pic={
    \fill[orcidlogocol] svg{M256,128c0,70.7-57.3,128-128,128C57.3,256,0,198.7,0,128C0,57.3,57.3,0,128,0C198.7,0,256,57.3,256,128z};
    \fill[white] svg{M86.3,186.2H70.9V79.1h15.4v48.4V186.2z}
                 svg{M108.9,79.1h41.6c39.6,0,57,28.3,57,53.6c0,27.5-21.5,53.6-56.8,53.6h-41.8V79.1z M124.3,172.4h24.5c34.9,0,42.9-26.5,42.9-39.7c0-21.5-13.7-39.7-43.7-39.7h-23.7V172.4z}
                 svg{M88.7,56.8c0,5.5-4.5,10.1-10.1,10.1c-5.6,0-10.1-4.6-10.1-10.1c0-5.6,4.5-10.1,10.1-10.1C84.2,46.7,88.7,51.3,88.7,56.8z};
  }
}

\newcommand\orcidicon[1]{\href{https://orcid.org/#1}{\mbox{\scalerel*{
\begin{tikzpicture}[yscale=-1,transform shape]
\pic{orcidlogo};
\end{tikzpicture}
}{ \mid }}}}

\newcommand{\ii}{\mathrm{i}}
\newcommand{\ee}{\mathrm{e}}

\newcommand{\bra}[1]{\langle#1|}
\newcommand{\ket}[1]{|#1\rangle}

\newcommand{\tr}{\mathrm{Tr}}

\newcommand{\FI}{\mathrm{FI}}
\newcommand{\QFI}{\mathrm{QFI}}
\newcommand{\WY}{\mathrm{WY}}
\newcommand{\QFIG}{\mathrm{QFIG}}
\newcommand{\WYG}{\mathrm{WYG}}

\newcommand{\Eqref}[1]{\hyperref[#1]{Eq.~(\ref*{#1})}}
\newcommand{\Eqnref}[1]{\hyperref[#1]{(\ref*{#1})}}
\newcommand{\Propref}[1]{\hyperref[#1]{Proposition~\ref*{#1}}}
\newcommand{\Obsref}[1]{\hyperref[#1]{Observation~\ref*{#1}}}
\newcommand{\Secref}[1]{\hyperref[#1]{Section~\ref*{#1}}}
\newcommand{\Appref}[1]{\hyperref[#1]{Appendix~\ref*{#1}}}
\newcommand{\Figref}[1]{\hyperref[#1]{Fig.~\ref*{#1}}}

\AddToNoCaseChangeList{\Eqref\Eqnref\Propref\Obsref\Secref\Appref\Figref}

\theoremstyle{plain}																		

\newtheorem{observation}{\bf Observation}

\theoremstyle{remark}																		

\newtheorem*{rem}{\bf Remark}

\newcounter{appsection}
\renewcommand{\theappsection}{\Alph{appsection}}

\newcommand{\Appsection}[1]{%
  \refstepcounter{appsection}%
  \setcounter{equation}{0}%
  \setcounter{thm}{0}%
  \setcounter{obsapp}{0}%
  \setcounter{defn}{0}%
  \renewcommand{\theequation}{\Alph{appsection}\arabic{equation}}%
  \renewcommand{\thethm}{\Alph{appsection}\arabic{thm}}%
  \renewcommand{\theobsapp}{\Alph{appsection}\arabic{obsapp}}%
  \renewcommand{\thedefn}{\Alph{appsection}\arabic{defn}}%
  \def\theHequation{appendix.\arabic{appsection}.\arabic{equation}}%
  \def\theHthm{appendix.\arabic{appsection}.\arabic{thm}}%
  \def\theHobsapp{appendix.\arabic{appsection}.\arabic{obsapp}}%
  \def\theHdefn{appendix.\arabic{appsection}.\arabic{defn}}%
  \section*{Appendix~\theappsection. #1}%
  \addcontentsline{toc}{section}{Appendix~\theappsection. #1}%
}

\begin{document}

\title{Genuine advantages of coherent feedback-control in quantum metrology}
\author{Leonardo S. V. Santos}
\email{leonardo.silva.vieira.santos@su.se}
\affiliation{Nordita, KTH Royal Institute of Technology and Stockholm University,
Hannes Alfvéns väg 12, 10691 Stockholm, Sweden}
\author{Stefan Nimmrichter}
\email{stefan.nimmrichter@uni-siegen.de}
\affiliation{Naturwissenschaftlich-Technische Fakultät, Universität Siegen, Walter-Flex-Straße 3, 57068 Siegen, Germany}
\date{\today}

\begin{abstract}
Quantum metrology seeks maximal precision in parameter estimation. Advances across platforms make coherent control in entanglement-assisted protocols increasingly feasible, yet when it offers a genuine advantage remains unclear. Here, we develop a general framework to address this question. Modelling repeated queries to a parameter-dependent channel as quantum combs, we derive upper bounds for all classical feedback-control strategies; violations certify a genuine coherent advantage. We apply the framework to thermometry, identifying regimes where quantum memory improves precision and nearly doubles the information rate. We also establish phase-sensing advantages in a proposed coupling of free electrons to a trapped-ion quantum processor,
using additional ions as quantum memories. Our results clarify when precision gains from coherent feedback-control justify its experimental overhead.
\end{abstract}
\maketitle

Quantum metrology studies the fundamental precision limits of estimating physical parameters through quantum measurements~\cite{PSOST18}. Demand for ultra-precise sensing, from gravitational-wave astronomy and quantum-enhanced magnetometry to ultracold thermometry, drives its rapid development~\cite{DRC17}.

Metrological protocols aim to maximise precision while minimising resource costs. Seemingly optimal strategies may exceed current experimental capabilities or be prohibitively expensive. Feedback helps navigate this trade-off: classical feedback measures the probe and adapts subsequent control using the resulting data, whereas coherent feedback-control couples the probe to quantum memory, preserving coherence across multiple channel uses. As trapped-ion~\cite{MCDGGHIKLPRSY21}, superconducting-circuit~\cite{BGGW21}, and cold-atom~\cite{GB17} platforms mature, high-precision coherent feedback-control becomes increasingly feasible but requires additional hardware, finer interaction control, and coherence across larger systems.

\begin{figure}
    \centering
    \includegraphics[width=1\linewidth]{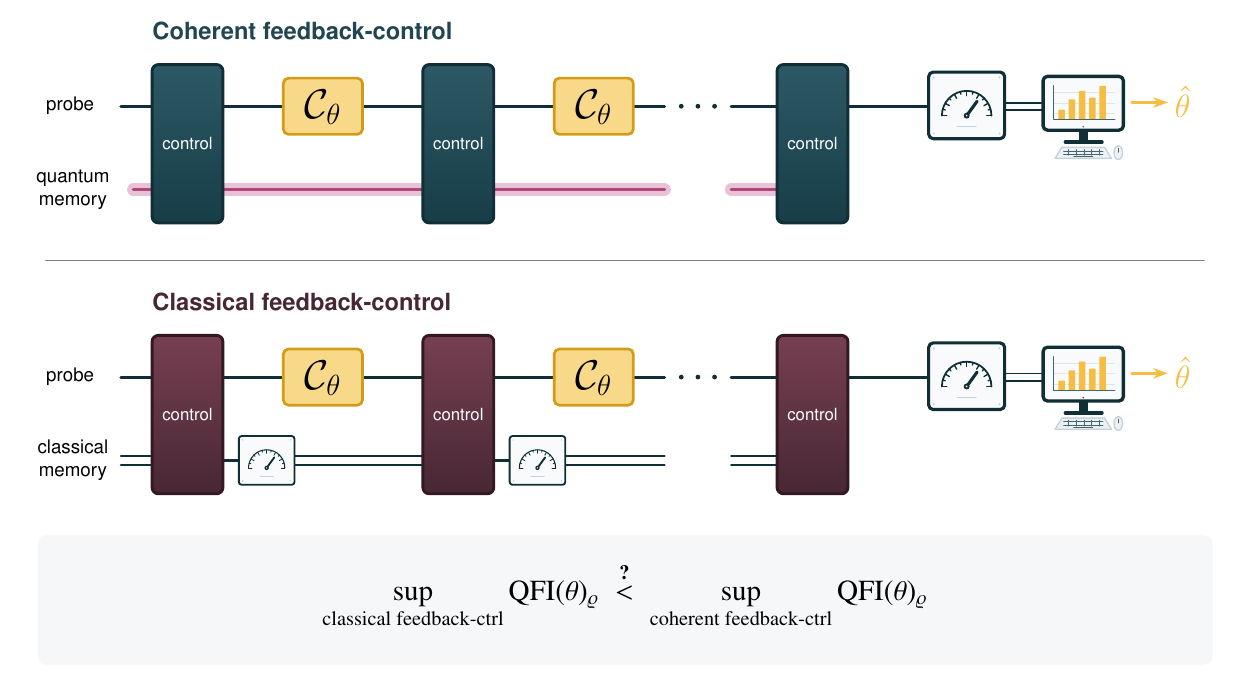}
    \caption{{\bf Classical versus coherent feedback-control.} Strategies estimating a parameter through repeated queries to a quantum channel may use adaptive protocols. With classical feedback-control, the probe may remain coherent, and classical data can be acquired and used to guide subsequent operations. Coherent feedback-control also allows the probe to be entangled with an auxiliary quantum memory that also remains coherent while the probe undergoes the channel. We ask when coherent feedback-control outperforms \emph{every} strategy restricted to classical feedback only.}
    \label{fig:adaptive_metrology}
\end{figure}

We ask when the extra cost of coherent feedback-control buys a metrological gain. A \emph{genuine} advantage means outperforming every classical feedback-control protocol. We formalise this comparison using higher-order quantum operations, or quantum combs, which represent estimation strategies that repeatedly query a parameter-dependent channel; see \Figref{fig:adaptive_metrology}. Despite substantial theoretical~\cite{BW00,F06,GLM06,FI08,EMD11,DM14,YF15,MRPCSM15,SSKD17,DCS17,PL17,PBP21,KW21,ZJ21,MJSBKP22,LHYY23,KGAD23,BLSM24,LY24,KDMCD25,ABM26} and experimental~\cite{AASDM02,HBBWP07,XHBWP11,YNWITAOTBRWHF12,BGNHPA15,BBDBMTH16,UBLVPMTSLSLRNMJ16,MLHWS20,HTCYXLG21,VCPCPHBCSOS23} advances in adaptive quantum metrology, general criteria for genuine coherent advantage have remained lacking. The main difficulty lies in the fact that beating a \emph{particular} feedback policy does not establish supremacy over \emph{every} classical strategy.

Here we solve this problem by establishing performance limits for classical feedback-control. We bound the quantum Fisher information (QFI) achievable by any classical strategy: exceeding a bound at the same query number certifies a genuine coherent advantage. The bounds capture quadratic and linear growth with channel uses, and we give a simpler way to estimate them. Asymptotically, when coherent feedback attains the maximum QFI-gain rate, a gap between the QFI and Wigner--Yanase gains further certifies an advantage.

The applications show the answer depends on the sensing task. For a qubit thermometer, one memory qubit attains the ultimate adaptive rate; whether the advantage warrants its cost depends on temperature and control time. At experimentally motivated temperatures and short interrogation times, memory can nearly double the information rate, whereas below a temperature threshold set by the interrogation time, an unentangled probe is optimal.

Phase sensing presents a different trade-off. In a proposed electron-mediated trapped-ion sensor~\cite{PBEJZHSBHRS26}, successive electrons acquire a sample-dependent phase, which measurement and feed-forward encode on the ion. If the detection/loss record is discarded, coherent feedback achieves a strictly higher asymptotic information rate; if retained, we determine both optimal rates and show that one memory qubit attains the coherent optimum. For both scenarios, we analysed sequences compatible with current state-of-art trapped ion processors~\cite{RMPSBSM22,Rans26}. These results demonstrate rigorous coherent feedback-control advantage in trapped-ion coupling schemes and related quantum sensors.

{\it Coherent feedback-control advantage.---} This work concerns the adaptive  parameter-estimation setting in \Figref{fig:adaptive_metrology}. The task is to estimate an unknown parameter $\theta$ encoded in a quantum channel $\mathcal{C}_\theta$. A probe undergoes $N$ sequential channel uses, interleaved with controls that may couple it to auxiliary systems. The output measurement statistics are then used to infer $\theta$.

The controls $\mathcal T_j$ are CPTP linear maps on the probe and auxiliary systems. Starting from the joint state $\sigma_{PA_0}^0$, probe $P$ undergoes $\mathcal C_\theta$ while auxiliary system $A_0$ undergoes a parameter-independent channel $\mathcal M_0$; $\mathcal T_1$ then acts on both, and the sequence repeats. The final state reads
\begin{align}\label{eq:comb_rho_theta}
\varrho_{\theta}^{(N)} &= \mathcal T_N\circ(\mathcal M_{N-1}\otimes\mathcal C_\theta)\circ\cdots\circ\mathcal T_2\circ(\mathcal M_1\otimes\mathcal C_\theta)\nonumber\\
&\quad\circ\mathcal T_1\circ(\mathcal M_0\otimes\mathcal C_\theta)(\sigma_{A_0P}^0)\equiv\mathrm{Comb}(\mathcal C_\theta,\dots,\mathcal C_\theta).
\end{align}
Here, $\mathrm{Comb}(X_1,\dots,X_N)$ is the multilinear CP map induced by the $\mathcal T_j$ and $\mathcal M_j$. Quantum combs are higher-order operations, specified constructively by circuits with controls and ancillas [as in \Eqref{eq:comb_rho_theta}] or axiomatically by CP, normalisation and causality~\cite{CDP09}. This lets us state properties of the induced map independently of a particular physical realisation. In particular, it allows a rigorous distinction between classical and coherent feedback-control:
\begin{itemize}
    \item[\bf (cl)] {\bf Classical feedback-control.}\label{item:a} A comb is implementable with classical feedback-control if it admits a realisation in which all the channels $\mathcal M_j$ are entanglement-breaking. Indeed, an entanglement-breaking channel can be written in the Holevo form~\cite{HSR03},
    \begin{equation}
    \mathcal M_j(\cdot) = \sum_{\lambda}\tr(E_\lambda^j\,\cdot\,) \,\varrho_\lambda^j,
    \end{equation}
    where $E_\lambda^j$ are POVM effects and $\varrho_\lambda^j$ are quantum states. Operationally, they correspond to a quantum measurement whose outcome programs a preparation channel. Since the measurement and preparation channels can be absorbed into the preceding and subsequent control operations, the feedback-control is purely classical,
    as represented by the variable $\lambda$.  
    \item[\bf (coh)] {\bf Coherent feedback-control.}\label{item:b} Quantum combs that do not admit an implementation using only classical feedback-control are those that genuinely require coherent feedback-control. 
\end{itemize}
The controller may keep the probe coherent between queries; the above distinction concerns the memory system bypassing each channel\footnote{An analogous distinction arises in multi-time measurement experiments to rule out models that attribute non-Markovianity solely to classical environmental memory~\cite{GC21,TQMM24,SGN25} and for certifying a quantum memory device~\cite{San26}.}.
No assumption is made about the size of those memories, so the final measurement can include a memory readout of information acquired at intermediate time. Parallel strategies are also included: in this scenario, the quantum memory stores copies of the probe, which are swapped with the probe used in the most recent call. In summary, the scenario depicted in \Figref{fig:adaptive_metrology} and \Eqref{eq:comb_rho_theta} is indeed as general as it could possibly be.


We ask whether optimal estimation of $\theta$ encoded in $\mathcal{C}_\theta$ requires quantum memory, i.e.,
\begin{equation}
\sup_{\text{classical feedback-ctrl}}\QFI(\theta)_{\varrho}\overset{\textbf{?}}{<} \sup_{\text{coherent feedback-ctrl}}\QFI(\theta)_{\varrho}.
\end{equation}
We quantify metrological efficiency by the quantum Fisher information (QFI), $\QFI(\theta)_\varrho = \tr(L_\theta^2\,\varrho_\theta)$, where the symmetric logarithmic derivative (SLD) $L_\theta$ satisfies $2\partial_\theta\,\varrho_\theta = \{L_\theta,\varrho_\theta\}$. We define the channel QFI as
\begin{equation}\label{eq:channel_QFI}
\QFI(\theta)_{\mathcal{C}}=\sup_{\text{States }\sigma_{PA}} \QFI(\theta)_{(\mathcal{C}\,\otimes\,\mathrm{id}_{A})(\sigma_{PA})},
\end{equation}
where $\sigma_{PA}$ ranges over parameter-independent joint input states of the probe and an arbitrary ancilla $A$~\cite{KW21}. See \Appref{app:metrology_glossary} for a brief review of the metrological concepts.

{\it Main results.---} Having made the notion of coherent feedback-control advantage precise, we now present bounds obeyed by every classical feedback-control protocol, the violation of which certifies genuine advantage. Proofs are given in \Appref{app:proofs}.

A key ingredient is the maximum QFI gain (QFIG) per channel use,
\begin{equation}\label{eq:Jcl_definition}
\QFIG(\theta)_{\mathcal C}=\sup_{\text{Traject. } \vartheta\mapsto \sigma_\vartheta}\left.\left[\QFI(\vartheta)_{\mathcal C_\vartheta(\sigma_\vartheta)}-\QFI(\vartheta)_{\sigma_\vartheta}\right]\right|_{\vartheta=\theta}.
\end{equation}
The supremum ranges over state trajectories \emph{on the input probe alone}. It measures the largest net QFI increase for inputs that may already carry parameter information. With this quantity, we establish our first main result.

\begin{observation}\label{obs:classical_QFI_bound}
For any protocol using $N$ queries and classical feedback-control only, the QFI of the final state satisfies
\begin{equation}\label{eq:main_ineq}
\QFI(\theta)_{\varrho^{(N)}}\overset{\textrm{\hyperref[item:a]{\bf (cl)}}}{\leq}\min_{k\in\{0,\ldots,N\}}\Bigl[k^2\QFI(\theta)_{\mathcal C}+(N-k)\QFIG(\theta)_{\mathcal C}\Bigr].
\end{equation}
Consequently, any protocol that violates this bound outperforms every protocol restricted to classical feedback-control with the same number $N$ of channel uses.
\end{observation}

The endpoints $k=0$ and $k=N$ give the linear and quadratic bounds $N\QFIG(\theta)_{\mathcal C}$ and $N^2\QFI(\theta)_{\mathcal C}$, respectively. Intermediate choices combine the Heisenberg bound for the first $k$ queries with a gain of at most $\QFIG(\theta)_{\mathcal C}$ per remaining query. For finite gain, the classical-feedback bound grows at most linearly in $N$, as in the shot-noise regime. For noiseless phase encoding, coherent phase accumulation makes $\QFIG$ diverge; evaluating $k=N$ separately recovers the Heisenberg-like bound $N^2\QFI(\theta)_{\mathcal C}$.


Evaluating $\QFIG$ may be annoying, as it requires optimising over all trajectories. To obtain a more tractable bound, we separate the sensitivity of the channel itself from its preservation of information already present in the input. Let $g(X,Y)_\varrho$ denote the SLD metric, normalised so that $g(\dot\sigma_\theta,\dot\sigma_\theta)_{\sigma_\theta}=\QFI(\theta)_\sigma$. Define
\begin{subequations}\label{eq:K_and_L_definition}
\begin{align}
K(\mathcal C_\theta)&=\sup_{\text{States }\sigma} g\bigl(\dot{\mathcal C}_\theta(\sigma),\dot{\mathcal C}_\theta(\sigma)\bigr)_{\mathcal C_\theta(\sigma)},\\
\text{and}\quad L(\mathcal C_\theta)&=\sup_{\text{States }\sigma \atop \text{Traceless } X}\frac{g\bigl(\mathcal C_\theta(X),\mathcal C_\theta(X)\bigr)_{\mathcal C_\theta(\sigma)}}{g(X,X)_\sigma}.
\end{align}
\end{subequations}
Here, $\sigma$ ranges over input states and $X$ over admissible traceless self-adjoint matrices. The quantity $K$ is the maximum output QFI for a parameter-independent input probe, while $L$ is the largest fraction of input QFI retained when the channel is fixed. They are indeed easier to calculate than the QFIG, and together they provide a bound for it.

\begin{observation}\label{obs:QFI_gain_bound}
If $K(\mathcal C_\theta)<\infty$ and $L(\mathcal C_\theta)<1$, then
\begin{equation}\label{eq:QFIG_KL_bound}
\QFIG(\theta)_{\mathcal C} \leq \frac{K(\mathcal C_\theta)}{1-L(\mathcal C_\theta)},
\end{equation}
and replacing $\QFIG(\theta)_{\mathcal C}$ by this upper bound in \Eqref{eq:main_ineq} yields a valid classical feedback-control bound.
\end{observation}

\Obsref{obs:classical_QFI_bound} is a sufficient test: failing to violate it does not rule out coherent feedback-control advantage. A complementary bound follows by tracking the Wigner-Yanase (WY) information, $\WY(\theta)_\varrho=4\tr[(\partial_\theta\sqrt{\varrho_\theta})^2]$. It is another possible quantisation of the FI~\cite{GI03}, and it is bounded by the QFI as in
\begin{equation}
\QFI(\theta)_\varrho\leq\WY(\theta)_\varrho\leq2\QFI(\theta)_\varrho.
\end{equation}
Similar to \Eqref{eq:Jcl_definition}, we define its maximal gain per query by
\begin{equation}\label{eq:WYG_definition}
\WYG(\theta)_{\mathcal C}=\sup_{\text{Traject. } \vartheta\,\mapsto\, \sigma_\vartheta}\Bigl[\WY(\vartheta)_{\mathcal C_\vartheta(\sigma_\vartheta)}-\WY(\vartheta)_{\sigma_\vartheta}\Bigr]\Bigr|_{\vartheta=\theta}.
\end{equation}
These quantities shall be particularly useful to compare asymptotic performance. Indeed, we define the optimal QFI per use in each class by
\begin{equation}\label{eq:asymptotic_QFI_rates}
\mathcal R_x(\theta)_{\mathcal C}=\lim_{N\to\infty}\sup_{\text{$x$ feedback-ctrl}}\frac{\QFI(\theta)_{\varrho^{(N)}}}{N},
\end{equation}
where $x=$ \hyperref[item:a]{cl} or \hyperref[item:b]{coh} refers to classical and coherent, respectively, and we say that there is an asymptotic coherent advantage if $\mathcal R_{\mathrm{cl}}(\theta)<\mathcal R_{\mathrm{coh}}(\theta)$. The next result provides a criterion for this advantage in terms of the WY information.

\begin{observation}\label{obs:asymptotic_advantage}
Suppose that $\QFIG(\theta)_{\mathcal C}<\infty$ and coherent feedback-control can achieve an asymptotic rate satisfying $\mathcal R_{\mathrm{coh}}(\theta)_{\mathcal C}\geq\QFIG(\theta)_{\mathcal C}$. Then
\begin{equation}\label{eq:gain_gap_criterion}
\QFIG(\theta)_{\mathcal C}>\WYG(\theta)_{\mathcal C}
\end{equation}
certifies asymptotic coherent feedback-control advantage.
\end{observation}

The attainability assumption has to be verified for the channel under consideration. This criterion is useful when a coherent protocol reaches the QFIG rate, so that the asymptotic slope in \Eqref{eq:main_ineq} cannot distinguish it from classical feedback-control, while \Eqref{eq:gain_gap_criterion} reveals a separation.

In what follows, we shall apply these results to some models relevant in the context of thermometry and sensing.


\begin{figure}
    \centering
    \includegraphics[width=1\linewidth]{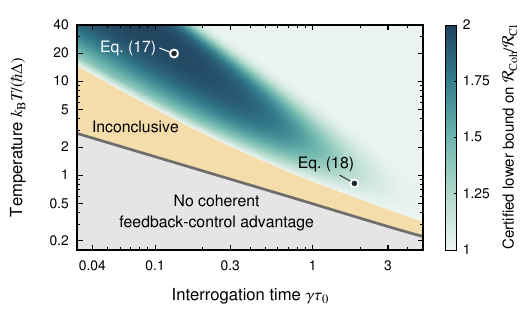}
    \caption{{\bf Advantage in qubit thermometry.} For the qubit thermometer, \Eqref{eq:QFIG_KL_bound} allows us to establish regions of certifiable quantum memory advantages. By determining the optimal strategy, we also establish a finite region with provable no advantage [\Eqref{eq:region_no_advantage}].}
    \label{fig:qubit_thermometer}
\end{figure}

{\it Thermometry.---} Temperature estimation is a key task in quantum metrology~\cite{MSC19}. For concreteness, we consider a two-level probe coupled to a bosonic thermal bath. Despite its simplicity, this model reveals how temperature and interrogation time govern the advantage of coherent over classical feedback-control.

The probe is a two-level system with an energy gap of $\hbar \Delta$. We denote the ratio between the probe-qubit energy gap and thermal fluctuation energy by $\vartheta = \hbar \Delta/k_{\rm B}T$. The encoding channel is the thermalisation map
\begin{equation}\label{eq:qubit_themometer1}
\mathcal C_\vartheta=\exp(\tau_{0}\,\mathcal L_\vartheta),
\end{equation}
where $\mathcal L_\vartheta$ is a Lindblad generator of the form
\begin{equation}\label{eq:qubit_themometer2}
\mathcal L_\vartheta = \gamma(\bar n_\vartheta+1)\mathcal D[\sigma_-]+ \gamma\bar n_\vartheta\mathcal D[\sigma_+],
\end{equation}
with $\bar n_\vartheta=(\ee^\vartheta-1)^{-1}$ and $\mathcal D[\sigma_{\pm}](\cdot) = \sigma_\pm \cdot \sigma_\mp-\{\sigma_\mp\sigma_\pm,\,\cdot\,\}/2$. Here, $\vartheta$ and $\gamma \tau_0$ define the scales of low or high temperatures and of fast or slow control respectively. Detailed calculations can be found in \Appref{app:qubit_thermometer}, which use the bound from \Obsref{obs:QFI_gain_bound}.

First, there is a simple optimal strategy: entangle the probe with a qubit memory, expose the probe to the bath, jointly measure the pair, and reset both. Repetition archives the ultimate adaptive limit. Importantly, this is \emph{one} possible optimal strategies; other coherent strategies (whether optimal or not) may be more suitable for specific experimental constraints. Nevertheless, knowing that this is an optimal strategy, we can establish rigorously a \emph{finite} temperature range over which quantum memory provides no advantage (see \Figref{fig:qubit_thermometer}, gray region). Indeed, at fixed interrogation time, the optimal preparation depends on temperature and, below a certain threshold, it reduces to a product state. This region has its boundary determined by the temperature and the interrogation time:
\begin{equation}\label{eq:region_no_advantage}
\begin{cases}
k_{\rm B}T\lesssim \hbar \Delta/(2\sqrt{\gamma \tau_0})\quad &\text{for }\gamma \tau_0 \ll 1\\ k_{\rm B}T\lesssim\hbar \Delta/[2\log(2\gamma \tau_0)]\quad &\text{for }\gamma \tau_0 \gg 1
\end{cases},
\end{equation}
corresponding to fast and slow control, respectively. Finally, a sufficiently hot bath rapidly thermalises the probe [at high temperatures, the thermalisation time is $\gamma\tau_{\rm th}\simeq \hbar \Delta/(2k_{\rm B}T)$]. The output then becomes insensitive to the probe's initial state. For fixed fast interrogation $\gamma \tau_0\ll 1$ (slow control gives negligible gains; see \Figref{fig:qubit_thermometer}), entanglement provides significant gains at
\begin{equation}
k_{\rm B} T\simeq -\hbar \Delta \, \frac{\log(\gamma \tau_0)}{2\gamma \tau_0}.
\end{equation}
The largest gains thus require sufficiently high temperatures and fast control.

This analysis helps assess when quantum memory is worthwhile. For example, Ref.~\cite{AJMCEYG25} reports a $5.327\,\mathrm{GHz}$ qubit with $\gamma/(2\pi)=70\,\mathrm{kHz}$ and bath occupation $\bar n_\vartheta=19.38$, corresponding to $T\simeq5.08\,\mathrm{K}$. Choosing $\tau_0=300\,\mathrm{ns}$ for these parameters gives
\begin{equation}\label{eq:epstein}
1.9729\lesssim\frac{\mathcal R_{\rm Coh}(T)_{\mathcal C}}{\mathcal R_{\rm Cl}(T)_{\mathcal C}}\lesssim1.9834.
\end{equation}
Quantum memory can thus nearly double the information per call. By comparison, Ref.~\cite{SBBWDG20} uses a $5.332\,\mathrm{GHz}$ qubit with $\gamma/(2\pi)=38\,\mathrm{MHz}$ and temperatures between $35$ and $210\,\mathrm{mK}$. Throughout this range, coherent feedback-control offers no advantage for $\tau_0\lesssim1.55\,\mathrm{ns}$; at $T=210\,\mathrm{mK}$ and $\tau_0=7.7\,\mathrm{ns}$, however, we obtain
\begin{equation}
1.1425\lesssim\frac{\mathcal R_{\rm Coh}(T)_{\mathcal C}}{\mathcal R_{\rm Cl}(T)_{\mathcal C}}\lesssim1.1827,
\end{equation}
a more modest certified gain than in \Eqref{eq:epstein}.

{\it Phase sensing.---} We now turn to phase sensing. Our analysis draws on a recent proposal to couple free electrons to a trapped-ion quantum processor~\cite{PBEJZHSBHRS26,ON14,Oka22}, yet it applies to any platform described by the same quantum channels. 

\begin{figure}
    \centering
    \includegraphics[width=1\linewidth]{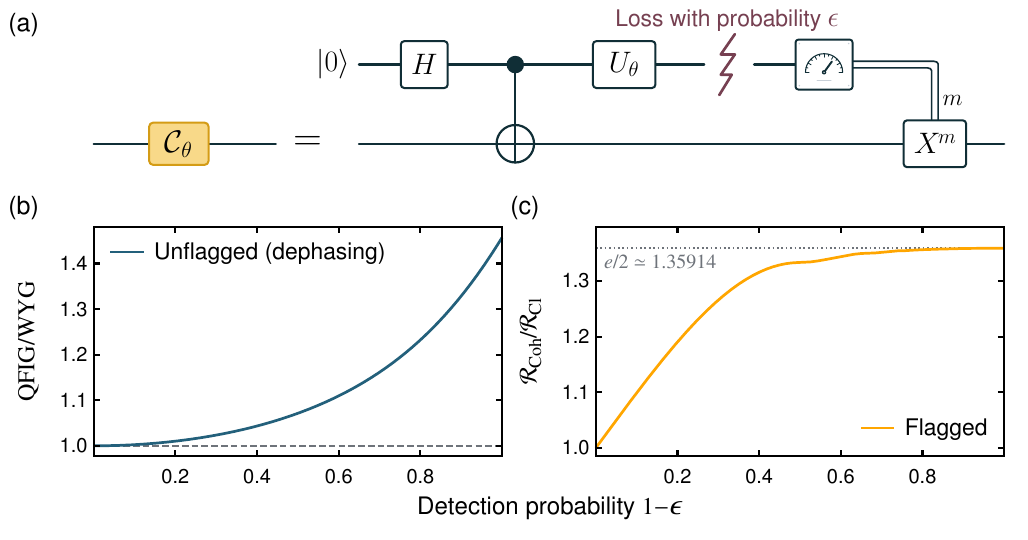}
    \caption{{\bf Advantage in electron-mediated phase sensing.} (a) Phase transfer from an electron to a trapped ion through measurement and feed-forward, subject to electron loss. Coherent feedback-control improves the asymptotic information rate whether the detection record is (b) discarded or (c) used. In (b), one has the certified lower bound on the coherent-to-classical ratio whereas (c) gives the exact ratio.}
    \label{fig:dennis_channel_plots}
\end{figure}

In this setup, a detected electron transfers the sample phase to the probe ion through measurement and feed-forward, implementing $U_\theta=\ee^{-\ii\theta\sigma_x/2}$ [\Figref{fig:dennis_channel_plots}(a)]. In the case of maximum electron-ion entanglement before sample interaction, and with loss probability $\epsilon$, the channel is
\begin{align}\label{eq:flagged_loss_channel_main}
\mathcal C_\theta^{\rm flag}(\cdot)&=(1-\epsilon)\ket{\texttt{detec.}}\!\bra{\texttt{detec.}}\otimes U_\theta\cdot U_\theta^\dagger\nonumber\\ &\quad+\epsilon\ket{\texttt{loss}}\!\bra{\texttt{loss}}\otimes\Delta_X(\cdot),
\end{align}
where $\Delta_X(\cdot)=(\cdot+\sigma_x\cdot\sigma_x)/2$. The orthogonal flags $\ket{\texttt{detec.}}$ and $\ket{\texttt{loss}}$ record detection or loss in each round. Their probabilities are independent of $\theta$, but keeping track of it changes the optimal protocols.

First, we consider a scenario where the flag is discarded. This means that this information is not accessible for programming subsequent controls between the ion that interacts with the electron and other ions used as memory. Then, the effective channel becomes
\begin{equation}
\mathcal C_\theta^{\rm unflag}(\,\cdot\,)=U_\theta\left[\left(1-\frac{\epsilon}{2}\right)\,\cdot\,+\frac{\epsilon}{2}\sigma_x\,\cdot\,\sigma_x\right]U_\theta^\dagger.
\end{equation}
This channel is equivalent to phase encoding under dephasing. We apply our \Obsref{obs:asymptotic_advantage} (see \Appref{app:dephasing}) to obtain
\begin{equation}
\mathcal R_{\rm Cl}^{\rm unflag}(\theta)\leq\WYG(\theta)_{\mathcal C^{\rm unflag}}<\mathcal R_{\rm Coh}^{\rm unflag}(\theta)=\frac{(1-\epsilon)^2}{\epsilon(2-\epsilon)}.
\end{equation}
The strict inequality establishes a genuine coherent feedback-control advantage~[\Figref{fig:dennis_channel_plots}(b)]. Experimentally restricted quantum control can beat unrestricted classical feedback. The End Matter gives an explicit protocol using M{\o}lmer--S{\o}rensen~\cite{SM99} gates and local rotations, compatible with trapped-ion qudit processor~\cite{RMPSBSM22}. In the low-loss regime, a five-level memory\footnote{We have not established the necessity of high-dimensional memories in the optimal adaptive protocol. Yet, numerical tensor-network optimisation finds that two memory qubits substantially outperform one at finite $N$~\cite{KDMCD25}.} already surpasses the classical bound, and, for $d\to \infty$, it approaches $45.7\%$ of advantage. 

With detection records, we solve the asymptotic comparison completely. Both classical and coherent controllers may condition their operations on detection or loss in \Eqref{eq:flagged_loss_channel_main}. For arbitrary adaptive strategies, we obtain
\begin{equation}
\QFI(\theta)_{\varrho^{(N)}}\leq N\frac{1-\epsilon}{\epsilon},
\end{equation}
and a single auxiliary qubit memory suffices to attain this bound asymptotically. We determine both optimal asymptotic rates:
\begin{subeqnarray}
\mathcal R_{\rm Coh}^{\rm flag}(\theta)&=&\frac{1-\epsilon}{\epsilon},\\ \text{and}\quad \mathcal R_{\rm Cl}^{\rm flag}(\theta)&=&(1-\epsilon)^\ell\left(\epsilon\ell^2+\frac{1-\epsilon}{\epsilon}\right),
\end{subeqnarray}
where $\ell = \lceil(1-\epsilon)/\epsilon\rceil$ (see \Appref{app:flagged_loss}). The flagged rate advantage is strict and reaches about $36\%$ more information per incident electron in the low-loss limit [\Figref{fig:dennis_channel_plots}(c)]. The End Matter gives an explicit trapped-ion implementation corresponding to the unrestricted coherent asymptotic optimum.

{\it Conclusion.---} Advances across quantum platforms are bringing precise coherent feedback-control within experimental reach. We establish rigorous criteria for certifying when sensors coupled to quantum memories achieve a genuine metrological gain. A violation of our bounds rules out every classical feedback-control strategy, however sophisticated it may be.

The applications connect these guarantees to noisy sensing models and explicit protocols built from available control operations. They turn a fundamental separation between classical and coherent feedback into a concrete experimental target. The framework also identifies where quantum memory is unnecessary, guiding the search for sensors whose additional quantum control delivers a provable gain.

Recent advances in integrated quantum platforms for sensing raise multiple practical problems regarding the cost-benefit ratio of quantum resources. Our results address the need for coherent feedback control utilising entanglement and quantum memory. A concrete future avenue of research concerns complexity-related issues such as the dimensionality of quantum memories, the number of MS gates, or circuit depth, when considered alongside our findings, could significantly sharpen our understanding of quantum advantages in sensing.

{\it Acknowledgments.---} We thank Peter Tirler for the discussions on trapped ions and for the feedbacks on early version of this manuscript. LSVS acknowledges support from the Wallenberg Initiative on Networks and Quantum Information (WINQ).

\bibliography{ref}

\onecolumngrid
\newgeometry{top=0.75in, bottom=1in, left=0.65in, right=0.65in}
\begin{center}
\vspace*{\baselineskip}
\hypertarget{SM}{\large\textbf{End Matter}}\\ \vspace{0.25cm}
\end{center}

\twocolumngrid

Here we present the protocols for the electron mediated phase-sensing in both scenarios described in the main text. An ion implements a probe qubit $P$, which interacts with electrons. The details of how to couple electrons to trapped ions are presented in Ref.~\cite{PBEJZHSBHRS26}. We describe how one can use other ions as a working quantum memory $M$ in adaptive strategies. 

We write states in probe--memory order, $\ket{PM}$ and denote $X_j$, $Y_j$ and $Z_j$ the standard Pauli matrices. Local rotations and M{\o}lmer--S{\o}rensen (MS) gates~\cite{SM99} are taken as
\begin{equation}
\begin{aligned}
R_a^j(\chi)&=\ee^{-\ii\chi\sigma_a^j/2}\quad \text{and}\quad
\mathrm{MS}_{\varphi}(\chi)&=\ee^{-\ii\chi\sigma_{\varphi,P}\,\otimes\,\sigma_{\varphi,M}/2},
\end{aligned}
\end{equation}
respectively, where $\sigma_{\varphi,j}=\cos\varphi\,X_j+\sin\varphi\,Y_j$. We take the loss probability $\epsilon$ and a reference phase $\theta_0$ as given. All QFIs below are evaluated locally at $\theta=\theta_0$. The reference phase is fixed during each run and may be adjusted between runs.

{\it Optimal protocol for the flagged channel.---} The asymptotically optimal adaptive strategy for the flagged channel [\Eqref{eq:flagged_loss_channel_main}] uses a single qubit as quantum memory. Throughout, we shall use the rotation
\begin{equation}\label{eq:Blambda}
B(\lambda)=\begin{pmatrix}\cos\lambda&-\sin\lambda\\\sin\lambda&\cos\lambda\end{pmatrix}
\end{equation}
on $(\ket{10},\ket{01})$, leaving $\ket{00}$ and $\ket{11}$ unchanged. This unitary is implementable with the chronological pulse sequence:
\begin{equation}\label{eq:flagged_ms_sequence}
R_z^M(-\pi/2)\rightarrow\mathrm{MS}_{0}(\lambda)\rightarrow\mathrm{MS}_{\pi/2}(\lambda)\rightarrow R_z^M(\pi/2).
\end{equation}
Each run uses $N$ incident electrons, whatever their subsequent fate happens to be, followed by one memory readout. All ion readouts below use the computational basis. At a high-level, the protocol reads as follows:
\begin{itemize}
\item[\bf 1.] {\bf Initiate.} Prepare $\ket{00}_{PM}$ and set $F=0$. The variable $F$ keeps track of the conditional QFI at $\theta_0$, calculated from the detection/loss record.

\item[\bf 2.] {\bf Set the controls.} Given $F$, compute
\begin{equation}\label{eq:flagged_programming_parameters}
r=\min\!\left\{\sqrt F,\frac{1-\epsilon}{\epsilon}\right\}\quad\text{and}\quad s=\sqrt{F-r^2}.
\end{equation}
For $s>0$, set $\alpha=\arctan(r/s)$ and $\beta=\arctan[(r+1)/s]$. For $s=0$, take $\alpha=\beta=\pi/2$, except at $F=0$, where $\alpha=0$. 
Apply $B(-\alpha)$.

\item[\bf 3.] {\bf Send one electron and respond to its outcome.} Prepare $\ket{+}_e=(\ket{0}_e+\ket{1}_e)/\sqrt2$ and flip $P$ only in electron path $1$. Apply an electron Hadamard $H_e \ee^{-\ii\theta Z_e/2}H_e$, then detect in the path basis. The electron has one of two fates:
\begin{itemize}
    \item[\bf (a)]{\bf It is detected:} The outcome $m$ induces $X_P^mU_\theta/\sqrt2$, with $U_\theta=\ee^{-\ii\theta X_P/2}$. Apply $X_P$ if $m=1$, then $R_x^P(-\theta_0)$ and $B(\beta)$. These correct the encoding to $U_{\theta-\theta_0}$ and return its phase information to memory. This adds $(1+2r)$ to the QFI stored in M, updating the variable $F$ as
    \begin{equation}\label{eq:flagged_detected_update}
    F\leftarrow F+1+2r.
    \end{equation}
    \item[\bf (b)]{\bf The electron is lost:} The channel applies $\Delta_X(\cdot)=(\cdot+\sigma_x\cdot\sigma_x)/2$ [cf.~\Eqref{eq:flagged_loss_channel_main} in main text]. Measure $X_P$ by applying $R_y^P(-\pi/2)$ before readout. For result $b=1$, apply $X_P$; this resets $P$ to $\ket{0}$. No operation on $M$ is needed. The loss removes $r^2$ of the local QFI; the remainder survives in memory, 
    \begin{equation}\label{eq:flagged_lost_update}
    F\leftarrow F-r^2.
    \end{equation}
\end{itemize}
After either branch, repeat from step~2 until all $N$ electrons have been sent.

\item[\bf 4.] {\bf Read out and repeat.} After the final branch, apply $R_x^M(\pi/2)$ and read out $M$, which contains the QFI amount $F$ about $\theta$. Reset both ions and start a new run.
\end{itemize}
For the first electron, $(\alpha,\beta)=(0,\pi/2)$: detection transfers its phase to $M$; loss leaves $F=0$. With ideal ion controls and readout, the achieved information rate is
\begin{equation}
\lim_{N\to\infty}\frac{\mathbb E[F_N]}{N}=\frac{1-\epsilon}{\epsilon}.
\end{equation}
The proof of the optimality of this protocol, as well as its supremacy over classical feedback-control strategies [see \Figref{fig:dennis_flagged_und_unflagged}(a)], is given in the Supplementary Material. 

{\it Adaptive protocol for the unflagged channel.---} For the unflagged channel (dephasing), we use a $d$-level memory ion $M$. In contrast to the previous protocol, here we do not claim optimality; instead, we seek to construct a protocol that provides an advantage over protocols restricted to classical memory and is compatible with currently available hardware.

The memory is prepared in $\ket{c}=\sum_\ell c_\ell\ket{\ell}$ and we impose
\begin{equation}\label{eq:unflagged_memory_amplitudes}
c_\ell\geq0 \quad\text{and}\quad c_{d-1-\ell}=c_\ell.
\end{equation}
The non-negativity condition causes no loss of QFI: if $c_\ell=|c_\ell|\ee^{\ii\phi_\ell}$, remove the phases with the unitary $\sum_\ell\ee^{-\ii\phi_\ell}\ket{\ell}\bra{\ell}$, which commutes with $V(s)$. The symmetry condition, in turn, is imposed to reduce the number of parameters in the optimisations below. The control is defined by the unitary
\begin{equation}\label{eq:unflagged_control}
V(s)=\sum_{\ell=0}^{d-1}R_y^P(sx_\ell)\otimes\ket{\ell}\bra{\ell}.
\end{equation}
Each qudit level coherently programs an y-rotation on the probe qubit. To reduce the number of two-ion gates, we impose
\begin{equation}\label{eq:unflagged_symmetry}
x_{d-1-\ell}=-x_\ell.
\end{equation}
We apply the qubit--qubit MS gate between $P$ and the two-level subspaces of $M$ spanned by $\ket{\ell}$ and $\ket{r}$, $r=d-1-\ell$; if necessary, one can apply single-ion pulses to transfer the selected states to an addressable transition and back\footnote{e.g., if the pair $(\ell, r)$ correspond to two $\rm D$ levels, one can coherently swap one of those levels with an addressable $\rm S$ level, apply the gate, and undo the swap~\cite{RMPSBSM22}.}. Conditioned on the memory levels $\ell$ and $r=d-1-\ell$, the probe undergoes $y$-rotations through angles $sx_\ell$ and $-sx_\ell$, respectively. These two conditional rotations can be implemented together by one selected MS gate with local rotations and phase corrections. All in all, \Eqref{eq:unflagged_symmetry} allows $V(s)$ to be implemented with $\lfloor d/2\rfloor$ MS gates.

The amplitudes $c_\ell$ and control strengths $x_\ell$ are chosen by the following optimisation. Consider phase shifts $\ket{\ell}\mapsto\ee^{-\ii u x_\ell}\ket{\ell}$ on the prepared memory, together with dephasing that reduces the coherence between levels $\ell$ and $r$ by $\ee^{-(x_\ell-x_r)^2/2}$. The resulting density matrix elements are
\begin{equation}\label{eq:unflagged_limit_state}
G(u)_{\ell r}=c_\ell c_r\,\ee^{-(x_\ell-x_r)^2/2}\ee^{-\ii u(x_\ell-x_r)}.
\end{equation}
Larger differences $|x_\ell-x_r|$ make the relative phases more sensitive to $u$, yet they reduce the coherences that carry this information. We choose $c_\ell$ and $x_\ell$ to maximise the QFI of this family with respect to $u$. The protocol below is designed so that this QFI determines its asymptotic information rate.

\begin{figure}
    \centering
    \includegraphics[width=1\linewidth]{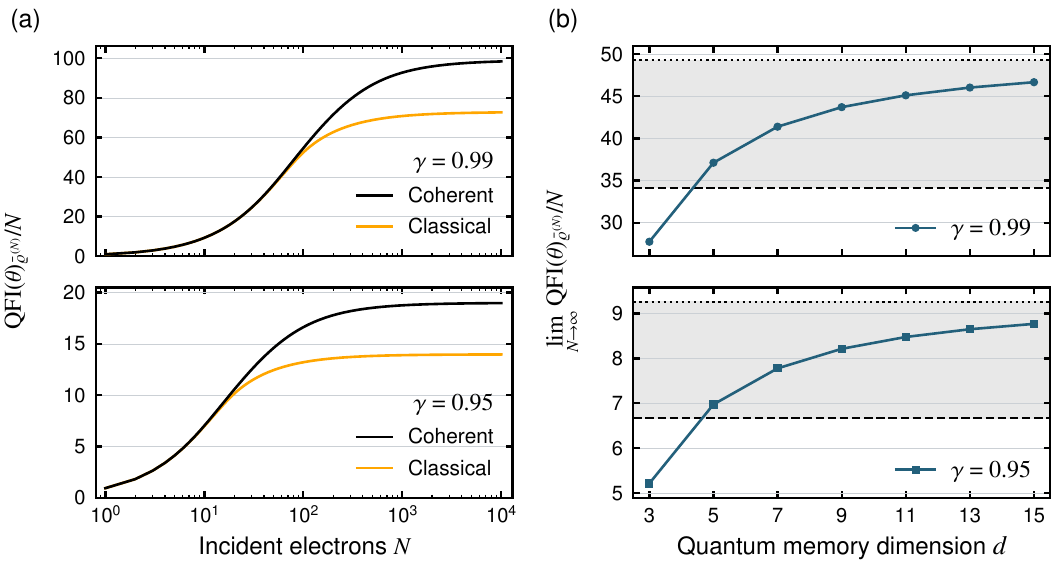}
    \caption{(a) QFI for the flagged channel [\Eqref{eq:flagged_loss_channel_main}] with finite $N$ for classical (yellow) versus coherent (black) asymptomatically optimal strategies. (b) Advantages for the unflagged channel as a function of quantum memory size. The bottom line corresponds to $\rm WYG$, while the top line corresponds to $\rm QFIG$. The gray region between them certifies the genuine advantage of coherent feedback-control.}
    \label{fig:dennis_flagged_und_unflagged}
\end{figure}

To calculate it, set $G=G(0)$, define $\Lambda_M=\sum_\ell x_\ell\ket{\ell}\bra{\ell}$, and diagonalise $G=\sum_a\nu_a\ket{v_a}\bra{v_a}$. The QFI equals 
\begin{equation}\label{eq:unflagged_constant_objective}
\mathcal J(c,x)=2\sum_{\substack{a,b\\\nu_a+\nu_b>0}}
\frac{(\nu_a-\nu_b)^2}{\nu_a+\nu_b}
\left|\bra{v_a}\Lambda_M\ket{v_b}\right|^2.
\end{equation}
Numerically maximise $\mathcal J$ subject to Eqs.~\Eqnref{eq:unflagged_memory_amplitudes} and \Eqnref{eq:unflagged_symmetry}, and denote the attained value by $f_d$. This calculation is performed once for each $d$, independently of $\epsilon$ and the number of electrons. The resulting amplitudes and control strengths are then used in the protocol below:
\begin{itemize}
\item[\bf 1.] {\bf Set the controls and initiate.} Choose $k$, the number of electrons sent between probe resets, and $n$, the number of repetitions of step~2. Each run therefore uses $N=nk$ incident electrons, including losses. Compute
\begin{equation}\label{eq:unflagged_programming_parameters}
\eta=\gamma^k,\quad \beta=\frac{2}{\sqrt{n(1-\eta^2)}},\quad\text{and}\quad \alpha=\eta\,\beta.
\end{equation}
Here $\eta$ is the decoherence factor after $k$ queries. Use the amplitudes $c_\ell$ and strengths $x_\ell$ obtained from the optimisation above. Prepare $M$ in $\ket{c}$ once at the beginning of the run, and keep the control parameters and reference phase $\theta_0$ fixed throughout.

\item[\bf 2.] {\bf Interrogate and reset the probe.} Prepare $P$ in $\ket{0}$ and apply $V(\alpha)$. Send $k$ electrons using the electron interrogation described for the flagged channel. Whenever an electron is detected with outcome $m$, apply $X_P^m$. After each query, whether the electron is detected or lost, apply $R_x^P(-\theta_0)$. Discard the detection/loss record after these corrections, then apply $V(-\beta)$ and reset $P$ to $\ket{0}$ while preserving the state of $M$. Perform this sequence $n$ times.

\item[\bf 3.] {\bf Read out the memory.} For the chosen settings, let $\rho_N(\delta)$ be the final memory state, where $\delta=\theta-\theta_0$. Calculate in advance $\rho_N(0)$ and its derivative at $\delta=0$, and determine the SLD $L_N$ from
\begin{equation}\label{eq:unflagged_readout_sld}
2\left.\partial_\delta\rho_N(\delta)\right|_{\delta=0}
=\{L_N,\rho_N(0)\}.
\end{equation}
The local QFI is $F_N=\tr[\rho_N(0)L_N^2]$. Diagonalise $L_N$ to obtain a unitary $W_N$ such that $W_N^\dagger L_NW_N$ is diagonal. After the last repetition of step~2, apply $W_N^\dagger$ to $M$ and read it out in the computational basis. This measurement reaches $F_N$ at $\theta=\theta_0$. Reset both ions and repeat the run.
\end{itemize}
The asymptotic QFI per incident electron is
\begin{equation}\label{eq:unflagged_achieved_rate}
\lim_{n\to\infty}\frac{F_{nk}}{nk}=f_d\frac{k\gamma^{2k}}{1-\gamma^{2k}},
\end{equation}
which allows us to certify advantage for a $d=5$ quantum memory [\Figref{fig:dennis_flagged_und_unflagged}(b)].

\onecolumngrid
\newgeometry{top=0.75in, bottom=1in, left=0.65in, right=0.65in}
\begin{center}
\vspace*{\baselineskip}
\hypertarget{SM}{\large\textbf{Supplementary Information}}\\ \vspace{0.25cm}
\end{center}

\twocolumngrid

\Appsection{A quantum metrology glossary}
\label{app:metrology_glossary}

Here we review definitions from the mathematical theory of quantum metrology that will be needed below. The purpose is to fix notation and definitions; for comprehensive expositions, we direct to Refs.~\cite{GI03,SK20,KW21} and references therein. \\

\paragraph{\bf a. Classical and quantum Fisher information.} We begin with the classical Fisher information (CFI), which underlies the subsequent notions. Let $\varrho_\theta$ be a smooth one-parameter family of quantum probe states encoding an unknown parameter $\theta$. To estimate $\theta$, one needs to perform a measurement represented by a POVM $M=(M_\omega)_{\omega\in\Omega}$. Measurement statistics are given by Born's rule, $P(\omega\!\mid\!\theta)=\tr(M_\omega\,\varrho_\theta)$. The CFI associated with this measurement is
\begin{equation}\label{eq:CFI_app}
\FI_M(\theta)_\varrho=\sum_{\omega\in\Omega}P(\omega\!\mid\!\theta)\left[\partial_\theta\log P(\omega\!\mid\!\theta)\right]^2.
\end{equation}
It quantifies the sensitivity of the induced outcome distribution to changes in $\theta$. Since the outcome distribution depends on the chosen measurement, so does the CFI. Maximising the CFI over all POVMs yields the quantum Fisher information (QFI),
\begin{equation}\label{eq:QFI_app}
\QFI(\theta)_\varrho=\sup_{\mathrm{POVMs}\,M}\FI_M(\theta)_\varrho.
\end{equation}
The QFI is thus the largest CFI obtainable from a state $\varrho = \varrho_\theta$ by any quantum measurement. \\

\paragraph{\bf b. Channel Fisher information.} We next pass from state families to parameter-dependent quantum channels. Let $\mathcal{C}_\theta$ be a differentiable one-parameter family of quantum channels, i.e., CPTP linear maps. The channel QFI is defined as
\begin{equation}
\QFI(\theta)_{\mathcal{C}}=\sup_{\text{States }\sigma_{PA}} \QFI(\theta)_{(\mathcal{C}\,\otimes\,\mathrm{id}_{A})(\sigma_{PA})}.
\end{equation}
The supremum is taken over all $\theta$-independent input states $\sigma_{PA}$ for the probe and for an arbitrary ancillary systems $A$. Consequently, it is the largest state QFI obtainable from a single use of the channel, including ancilla-assisted strategies. 

Other inequivalent extensions of the QFI from states to channels can also be defined; see Ref.~\cite{KW21} for a in-depth discussion. The definition above is particularly convenient because it is expressed directly in terms of the state QFI and is therefore naturally compatible with it. \\

\paragraph{\bf c. Symmetric logarithmic derivative.} The operational definition of the QFI admits an equivalent formulation in terms of the symmetric logarithmic derivative (SLD). For a differentiable state family $\varrho_\theta$, the SLD is a self-adjoint operator satisfying
\begin{equation}
2\,\partial_\theta\,\varrho_\theta = L_\theta\,\varrho_\theta+ \varrho_\theta \,L_\theta.
\end{equation}
The QFI can then be written as [cf.~\Eqref{eq:CFI_app}],
\begin{equation}\label{eq:QFI_g}
\QFI(\theta)_{\varrho}=\tr(\varrho_\theta L_\theta^2).
\end{equation}
When $\varrho_\theta$ is full rank, the SLD is unique. For rank-deficient states, it need not be unique, but the resulting QFI is independent of this choice. \\

\paragraph{\bf d. QFI metric.} The SLD does more than merely mimicking the classical definition. Indeed, its symmetric form allows the QFI to be computed directly from the state family and reveals the geometric interpretation of the QFI as a metric on the space of quantum states.

Let $t\mapsto\varrho_t$ be a differentiable curve of full-rank states. Its derivative $\partial_t\,\varrho_t$ is a traceless Hermitian matrix. Such matrices describe infinitesimal variations of $\varrho_t$ and are called \emph{tangent vectors}; yet, in spite to the jargon, they are still operators on the probe Hilbert space, not vectors in it. 

The QFI metric assigns an inner product to these matrices. For tangent vectors $X$ and $Y$, let $L_X$ and $L_Y$ denote the SLDs obtained by replacing $\partial_\theta\,\varrho_\theta$ in the preceding definition by $X$ and $Y$, respectively. Then
\begin{equation}
2g(X,Y)_{\varrho}=\tr\!\left[\varrho\left(L_XL_Y+L_YL_X\right)\right].
\end{equation}
In particular, for the family $\theta\mapsto\varrho_\theta$,
\begin{equation}
\QFI(\theta)_\varrho=g(\partial_\theta\,\varrho_\theta,\partial_\theta\,\varrho_\theta)_{\varrho_\theta}.
\end{equation}
Thus, the QFI is the squared speed of the curve $\theta\mapsto\varrho_\theta$ with respect to this metric. \\

\paragraph{\bf e. Wigner--Yanase information.} The QFI is not the only way to quantise the CFI. Indeed, the CFI \Eqnref{eq:CFI_app} can equivalently be written as
\begin{equation}
\FI_M(\theta)_\varrho=4\sum_{\omega\in\Omega}\left(\partial_\theta\sqrt{P(\omega\!\mid\!\theta)}\right)^2.
\end{equation}
This expression suggests another quantisation: replace the probability distribution by a density matrix, the scalar square root by the positive operator square root, and the sum by the trace. The resulting quantity,
\begin{equation}\label{eq:WY_information_app}
\WY(\theta)_\varrho=4\,\tr\!\left[\left(\partial_\theta\sqrt{\varrho_\theta}\right)^2\right],
\end{equation}
is called the \emph{Wigner--Yanase (WY) information}. For commuting state families, it reduces to the CFI and therefore coincides with the QFI.

The WY information depends quadratically on the infinitesimal variation of the state and thus gives rise to a metric. For a full-rank state $\varrho$ and an infinitesimal variation $X$, set $\delta_X\sqrt{\varrho}=\left.\partial_t
\sqrt{\varrho+tX}
\right|_{t=0}$. Since $\delta_X\sqrt{\varrho}$ depends linearly on $X$, the symmetric bilinear form $h$,
\begin{equation}
h(X,Y)_{\varrho}=4\,\tr\!\left[\left(\delta_X\sqrt{\varrho}\right)\left(\delta_Y\sqrt{\varrho}\right)\right],
\end{equation}
defines the WY metric. By construction,
\begin{equation}\label{eq:WY_h}
\WY(\theta)_\varrho=h(\partial_\theta\,\varrho_\theta,\partial_\theta\,\varrho_\theta)_{\varrho_\theta},
\end{equation}
similarly to \Eqref{eq:QFI_g}. 

The square-root representation can make the geometry easier to analyse because it expresses the metric through the ordinary trace inner product between matrices. Moreover, the WY information and the QFI satisfy
\begin{equation}\label{eq:QFI_WFI_ineq}
\QFI(\theta)_\varrho\leq\WY(\theta)_\varrho\leq2\QFI(\theta)_\varrho.
\end{equation}
The WY information therefore provides two-sided control of the QFI up to a universal factor of two. 

\Appsection{Proof of Observations 1, 2 and 3}
\label{app:proofs}

\subsection{Setting the stage}

We start by describing the general strategy used to bound the QFI generated by the remaining uses of a parameter-dependent channel in an adaptive protocol that uses only classical feedback-control.

\begin{figure}
    \centering
    \includegraphics[width=1\linewidth]{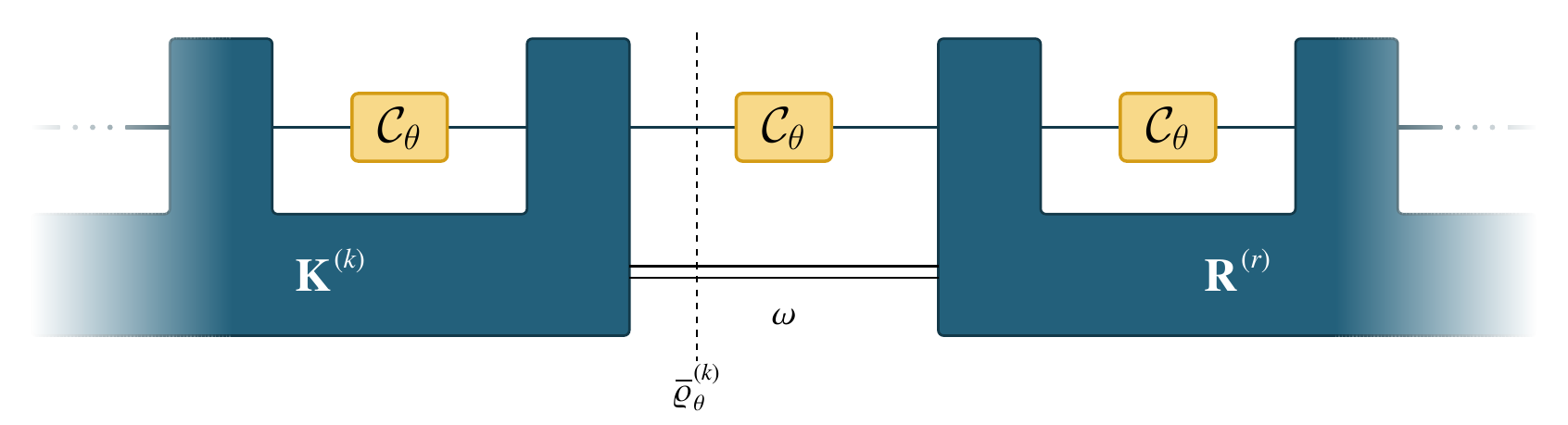}
    \caption{Two quantum combs interconnected by a classical register and a quantum probe.}
    \label{fig:adaptive_comb}
\end{figure}

Consider an adaptive protocol represented by an $N$-slot comb, into which $N$ copies of $\mathcal C_\theta$ are inserted. We cut the protocol after the first $k$ uses and write
\begin{equation}
N=k+r,
\end{equation}
where $r$ is the number of remaining uses. Denote the portion of the comb preceding the cut by $\mathbf K^{(k)}$, and the continuation by $\mathbf R^{(r)}$. Both are higher-order operations before the corresponding copies of $\mathcal C_\theta$ are inserted. This decomposition is illustrated schematically in \Figref{fig:adaptive_comb}.

Let $\varrho_0$ be the parameter-independent initial state. After inserting the first $k$ copies of $\mathcal C_\theta$ into $\mathbf K^{(k)}$, the state at the cut is
\begin{align}
\bar{\varrho}_{\theta}^{(k)}&=\mathbf K^{(k)}\big[\mathcal C_\theta^{\otimes k}\big](\varrho_0)\nonumber\\ &=\sum_{\omega\in\Omega}P_k(\omega\!\mid\!\theta)\,\ket{\omega}\bra{\omega}\otimes\varrho_{\omega\mid\theta}^{(k)}.
\end{align}
This corresponds to a classical-quantum state where $\omega$ contains the classical record, as large as it needs to be, during the first $k$ uses; $P_k(\omega\!\mid\!\theta)$ is the probability of that record, and $\varrho_{\omega\mid\theta}^{(k)}$ is the corresponding normalised probe state. The overbar indicates that the classical record is included in the state.

Inserting the remaining $r$ copies of $\mathcal C_\theta$ into $\mathbf R^{(r)}$ gives the continuation channel
\begin{equation}
\mathcal D_\theta^{(r)}=\mathbf R^{(r)}\big[\mathcal C_\theta^{\otimes r}\big].
\end{equation}
The restriction to classical memory means that any information passed from the first part of the protocol to the continuation while bypassing the remaining channel uses is contained the classical register. The record may control the continuation, but it remains very classical. Accordingly,
\begin{equation}
\mathcal D_\theta^{(r)}\left(\ket{\omega}\bra{\omega}\otimes \cdot\right)=\ket{\omega}\bra{\omega}\otimes\mathcal D_{\omega,\,\theta}^{(r)}(\cdot),
\end{equation}
where $\mathcal D_{\omega,\theta}^{(r)}$ is the continuation channel conditioned on the record $\omega$. The final conditional state is therefore
\begin{equation}
\varrho_{\omega\mid\theta}^{(N)}=\mathcal D_{\omega,\,\theta}^{(r)}\left(\varrho_{\omega\mid\theta}^{(k)}\right),
\end{equation}
and the final classical--quantum state is
\begin{align}
\bar{\varrho}_{\theta}^{(N)}&=\mathcal D_\theta^{(r)}\left(\bar{\varrho}_{\theta}^{(k)}\right)\nonumber\\ &=\sum_{\omega\in\Omega}P_k(\omega\!\mid\!\theta)\,\ket{\omega}\bra{\omega}\otimes\varrho_{\omega\mid\theta}^{(N)}.
\end{align}

To quantify the increase in QFI produced by a single use of $\mathcal C_\theta$, we define
\begin{equation}\label{eq:QFIG_definition_app}
\QFIG(\theta)_{\mathcal C}=\sup_{\text{Traject. } \vartheta\mapsto \sigma_\vartheta}\left.\left[\QFI(\vartheta)_{\mathcal C_\vartheta(\sigma_\vartheta)}-\QFI(\vartheta)_{\sigma_\vartheta}\right]\right|_{\vartheta=\theta}.
\end{equation}
The supremum is taken over all differentiable families of states $\vartheta \mapsto \sigma_{\vartheta}$ on the input system of $\mathcal C_\vartheta$, defined in a neighbourhood of $\theta$. Thus, $\QFIG(\theta)_{\mathcal C}$ is the largest net increase in QFI that one use of the channel can produce when its input may already contain information about the parameter. One can similarly define the same kind of function for the WY information
\begin{equation}\label{eq:WYG_definition_app}
\WYG(\theta)_{\mathcal C}=\sup\left.\left[\WY(\vartheta)_{\mathcal C_\vartheta(\sigma_\vartheta)}-\WY(\vartheta)_{\sigma_\vartheta}\right]\right|_{\vartheta=\theta}.
\end{equation}
Since there is no order between $\QFIG$ and $\WYG$, it will be useful to keep track of both in order to obtain as good as possible bounds.

With this notation, the problem reduces to bounding the QFI gained by each conditional continuation $\mathcal D_{\omega,\theta}^{(r)}$ and then combining the resulting bounds over the classical records. The argument takes different forms in two distinct regimes. We treat these regimes separately and interpolate between the resulting bounds at the end.

In order to avoid getting lost into elementary yet lengthy symbolic manipulations, some steps will be postponed until the end of this appendix [indicated ``(!)'' throughout].

\subsection{The Heisenberg mechanism}

First, use the following decomposition for the QFI
\begin{align}\label{eq:first_decomposition}
\QFI(\theta)_{\bar{\varrho}^{(N)}}={}&\FI(\theta)_{P_k}+\sum_{\omega\in\Omega}P_k(\omega\!\mid\!\theta)\QFI(\theta)_{\varrho_{\omega}^{(N)}}\nonumber\\ \overset{(!)}{=}{}&g\big(\mathcal D_{\theta}^{(r)}(\dot{\bar{\varrho}}_{\theta}^{(k)}),\mathcal D_{\theta}^{(r)}(\dot{\bar{\varrho}}_{\theta}^{(k)})\big)_{\bar{\varrho}_{\theta}^{(N)}} \nonumber \\ &\quad+g\big(\dot{\mathcal D}_{\theta}^{(r)}(\bar{\varrho}_{\theta}^{(k)}),\dot{\mathcal D}_{\theta}^{(r)}(\bar{\varrho}_{\theta}^{(k)})\big)_{\bar{\varrho}_{\theta}^{(N)}} \nonumber \\ &\quad+2g\big(\dot{\mathcal D}_{\theta}^{(r)}(\bar{\varrho}_{\theta}^{(k)}),\mathcal D_{\theta}^{(r)}(\dot{\bar{\varrho}}_{\theta}^{(k)})\big)_{\bar{\varrho}_{\theta}^{(N)}}.
\end{align}
Hereafter, a dot denotes differentiation with respect to $\theta$. Next, apply the Cauchy--Schwarz inequality to the terms on the right-hand side of \Eqref{eq:first_decomposition} to obtain
\begin{align}\label{eq:first_inequality}
\QFI(\theta)_{\bar{\varrho}^{(N)}}\overset{(!)}{\leq}{}&\Bigg(\sqrt{g\big(\mathcal D_{\theta}^{(r)}(\dot{\bar{\varrho}}_{\theta}^{(k)}),\mathcal D_{\theta}^{(r)}(\dot{\bar{\varrho}}_{\theta}^{(k)})\big)_{\bar{\varrho}_{\theta}^{(N)}}}\nonumber \\ &\quad+\sqrt{g\big(\dot{\mathcal D}_{\theta}^{(r)}(\bar{\varrho}_{\theta}^{(k)}),\dot{\mathcal D}_{\theta}^{(r)}(\bar{\varrho}_{\theta}^{(k)})\big)_{\bar{\varrho}_{\theta}^{(N)}}}\Bigg)^2.
\end{align}
This step bounds the mixed term on the right-hand side of
\Eqref{eq:first_decomposition} entirely in terms of the two diagonal terms; it throws away the mixed derivative terms. This is useful because the remaining terms satisfy
\begin{subeqnarray}\label{eq:g_bounds}
g\big(\mathcal D_{\theta}^{(r)}(\dot{\bar{\varrho}}_{\theta}^{(k)}),\mathcal D_{\theta}^{(r)}(\dot{\bar{\varrho}}_{\theta}^{(k)})\big)_{\bar{\varrho}_{\theta}^{(N)}}&\overset{(!)}{\leq}&\QFI(\theta)_{\bar{\varrho}^{(k)}}, \\ \text{and}\quad g\big(\dot{\mathcal D}_{\theta}^{(r)}(\bar{\varrho}_{\theta}^{(k)}),\dot{\mathcal D}_{\theta}^{(r)}(\bar{\varrho}_{\theta}^{(k)})\big)_{\bar{\varrho}_{\theta}^{(N)}}&\overset{(!)}{\leq}&\QFI(\theta)_{\mathcal D^{(r)}}.
\end{subeqnarray}
Therefore, \Eqref{eq:first_inequality} becomes
\begin{equation}\label{eq:second_inequality}
\QFI(\theta)_{\bar{\varrho}^{(N)}}\leq\left(\sqrt{\QFI(\theta)_{\bar{\varrho}^{(k)}}}+\sqrt{\QFI(\theta)_{\mathcal D^{(r)}}}\right)^2.
\end{equation}
One may further get rid off the dependence on the continuation channel
$\mathcal D_{\theta}^{(r)}$. As it is obtained by inserting
$r$ copies of $\mathcal C_\theta$ into $\mathbf R^{(r)}$, one has
\begin{equation}\label{eq:continuation_channel_bound}
\QFI(\theta)_{\mathcal D^{(r)}}\overset{(!)}{\leq} r^2\QFI(\theta)_{\mathcal C}.
\end{equation}
Substituting this inequality into
\Eqref{eq:second_inequality} yields
\begin{equation}\label{eq:final_ineq}
\QFI(\theta)_{\bar{\varrho}^{(N)}}\leq\left(\sqrt{\QFI(\theta)_{\bar{\varrho}^{(k)}}}+r\sqrt{\QFI(\theta)_{\mathcal C}}\right)^2.
\end{equation}

\subsection{The shot-noise mechanism}

Immediately before the $k$th use of $\mathcal C_\theta$, the classical--quantum state can be written as
\begin{equation}
\bar{\varrho}_\theta^{(k-1)}=\sum_{\omega}P_{k-1}(\omega\!\mid\!\theta)\,\ket{\omega}\bra{\omega}\otimes\varrho_{\omega\mid\theta}^{(k-1)},
\end{equation}
Immediately after the $k$th use, and before the following
parameter-independent control, the state is
\begin{equation}\label{eq:big_state}
(\mathrm{id}\otimes \mathcal C_\theta)(\bar{\varrho}_\theta^{(k-1)}) = \sum_{\omega}P_{k-1}(\omega\!\mid\!\theta)\,\ket{\omega}\bra{\omega}\otimes\mathcal C_\theta\bigl(\varrho_{\omega\mid\theta}^{(k-1)}\bigr).
\end{equation}
Using the decomposition of the QFI for a state with an orthogonal
classical register gives
\begin{align}
&\QFI(\theta)_{(\mathrm{id}\otimes \mathcal C_\theta)(\bar{\varrho}_\theta^{(k-1)})}-\QFI(\theta)_{\bar{\varrho}^{(k-1)}}\nonumber \\ &\quad=\sum_{\omega}P_{k-1}(\omega\!\mid\!\theta)\left[\QFI(\theta)_{\mathcal C_\theta\big(\varrho_{\omega\mid\theta}^{(k-1)}\big)}-\QFI(\theta)_{\varrho_{\omega\mid\theta}^{(k-1)}}\right]\nonumber\\ &\quad\leq\QFIG(\theta)_{\mathcal C}.
\end{align}
where the inequality follows
from the definition of $\QFIG(\theta)_{\mathcal C}$. The parameter-independent control following the $k$th use produces
\begin{equation}
\bar{\varrho}_\theta^{(k)}=\sum_{\omega}P_k(\omega\!\mid\!\theta)\,\ket{\omega}\bra{\omega}\otimes\varrho_{\omega\mid\theta}^{(k)}.
\end{equation}
Monotonicity of the QFI under this control gives
\begin{align}
\QFI(\theta)_{\bar{\varrho}^{(k)}}&\leq\QFI(\theta)_{\left(\sum_{\omega}P_{k-1}(\omega\mid\theta)\,\ket{\omega}\bra{\omega}\otimes\mathcal C_\theta\bigl(\varrho_{\omega\mid\theta}^{(k-1)}\bigr)\right)}\nonumber\\ &\leq\QFI(\theta)_{\bar{\varrho}^{(k-1)}}+\QFIG(\theta)_{\mathcal C}.
\end{align}
Since the initial probe state $\varrho_0$ is independent of $\theta$, $\QFI(\theta)_{\varrho_0}=0$. Iterating the preceding inequality over the first $k$ uses therefore yields
\begin{equation}
\QFI(\theta)_{\bar{\varrho}^{(k)}}\leq k\,\QFIG(\theta)_{\mathcal C}.
\end{equation}
Applying the same argument to the remaining $r=N-k$ uses gives
\begin{align}
\QFI(\theta)_{\bar{\varrho}^{(N)}}&\leq\QFI(\theta)_{\bar{\varrho}^{(k)}}+r\,\QFIG(\theta)_{\mathcal C}\nonumber\\ &\leq(k+r)\,\QFIG(\theta)_{\mathcal C}\nonumber\\ &=N\,\QFIG(\theta)_{\mathcal C}.
\end{align}
Any parameter-independent final processing can only decrease the QFI,
so the same bound holds for the final output state.

All the derivation above can be mimicked using WY instead of the QFI. By doing so, one obtains
\begin{equation}
\WY(\theta)_{\bar{\varrho}^{(N)}}\leq N\,\WYG(\theta)_{\mathcal C},
\end{equation}
which, together with \Eqref{eq:QFI_WFI_ineq} leads to
\begin{equation}\label{eq:QFI_NWYG}
\QFI(\theta)_{\bar{\varrho}^{(N)}}\leq N\,\WYG(\theta)_{\mathcal C}.
\end{equation}

\subsection{Interpolating shot-noise and Heisenberg}

To combine the two mechanisms, use the Heisenberg bound for the first
$k$ uses and the classical-memory gain bound for the remaining
$r=N-k$ uses. One then obtains
\begin{align}
\QFI(\theta)_{\bar{\varrho}^{(N)}}&\leq\QFI(\theta)_{\bar{\varrho}^{(k)}}+r\QFIG(\theta)_{\mathcal C}\nonumber\\ &\leq k^2\QFI(\theta)_{\mathcal C}+r\QFIG(\theta)_{\mathcal C}.
\end{align}
Since this inequality is valid for every decomposition $N=k+r$, the
optimal bound obtained from these two mechanisms is
\begin{align}\label{eq:QFI_QFIG_N}
\QFI(\theta)_{\bar{\varrho}^{(N)}}&\leq\min_{0\leq k\leq N}\Bigl[k^2\QFI(\theta)_{\mathcal C}+(N-k)\QFIG(\theta)_{\mathcal C}\Bigr].
\end{align}
The choices $k=N$ and $k=0$ recover, respectively,
\begin{subeqnarray}\label{eq:QFI_QFIG_N2}
\QFI(\theta)_{\bar{\varrho}^{(N)}}&\leq&N^2\QFI(\theta)_{\mathcal C},\\ \text{and}\quad\QFI(\theta)_{\bar{\varrho}^{(N)}}&\leq&N\QFIG(\theta)_{\mathcal C}.
\end{subeqnarray}
Intermediate values of $k$ describe the crossover between these two regimes. The quadratic contribution does \emph{not} distinguish between classical and coherent strategies; indeed, its role here is to prevent the bound to become unnecessarily loose in situations where the QFIG diverges.

\subsection{Bounding the QFI gain}

Since computing $\QFIG$ is difficult in general, it is useful to find ways to bound it. For an arbitrary differentiable family $\theta\mapsto\sigma_\theta$,
\begin{equation}
\partial_\theta\,\mathcal C_\theta(\sigma_\theta)=\mathcal C_\theta(\dot{\sigma}_\theta)+\dot{\mathcal C}_\theta(\sigma_\theta).
\end{equation}
Applying the Cauchy--Schwarz inequality for the QFI metric therefore gives
\begin{align}
\sqrt{\QFI(\theta)_{\mathcal C(\sigma)}}&\leq\sqrt{g\left(\mathcal C_\theta(\dot{\sigma}_\theta),\mathcal C_\theta(\dot{\sigma}_\theta)\right)_{\mathcal C_\theta(\sigma_\theta)}}\nonumber \\ &\quad+\sqrt{g\left(\dot{\mathcal C}_\theta(\sigma_\theta),\dot{\mathcal C}_\theta(\sigma_\theta)\right)_{\mathcal C_\theta(\sigma_\theta)}}\nonumber\\ &\leq\sqrt{L(\mathcal C_\theta)\QFI(\theta)_\sigma}+\sqrt{K(\mathcal C_\theta)},
\end{align}
where
\begin{subeqnarray}\label{eq:K_and_L_definition_SM}
K(\mathcal C_\theta)&=&\sup g\left(\dot{\mathcal C}_\theta(\sigma),\dot{\mathcal C}_\theta(\sigma)\right)_{\mathcal C_\theta(\sigma)},\\ \text{and}\qquad L(\mathcal C_\theta)&=&\sup\frac{g\left(\mathcal C_\theta(\dot{\sigma}_\theta),\mathcal C_\theta(\dot{\sigma}_\theta)\right)_{\mathcal C_\theta(\sigma_\theta)}}{\QFI(\theta)_\sigma}.
\end{subeqnarray}
The supremum in $K$ is over all input states, while
the supremum in $L$ is over all differentiable
families of input states. Consequently,
\begin{align}
&\QFI(\theta)_{\mathcal C(\sigma)}-\QFI(\theta)_\sigma\nonumber \\ &\leq-\big[1-L(\mathcal C_\theta)\big]\QFI(\theta)_\sigma+2\sqrt{L(\mathcal C_\theta)K(\mathcal C_\theta)\QFI(\theta)_\sigma}+K(\mathcal C_\theta)\nonumber\\ &=\frac{K(\mathcal C_\theta)}{1-L(\mathcal C_\theta)}-\big[1-L(\mathcal C_\theta)\big]\Bigg(\sqrt{\QFI(\theta)_\sigma}-\frac{\sqrt{L(\mathcal C_\theta)K(\mathcal C_\theta)}}{1-L(\mathcal C_\theta)}\Bigg)^2.
\end{align}
Since the second term subtracted from the first is obviously positive, throwing it away and then taking the supremum over all differentiable families $\theta\mapsto\sigma_\theta$ yields
\begin{equation}\label{eq:computable_JCM_bound}
\QFIG(\theta)_{\mathcal C}\leq\frac{K(\mathcal C_\theta)}{1-L(\mathcal C_\theta)}.
\end{equation}
$K$ and $L$ are still annoying to compute, but they do not require optimisation of QFI over parametrised families.

\subsection{Asymptotic advantage}

Finally, we analyse for the possibility of asymptotic advantages of coherent-feedback control. This is particularly useful to determine advantages when there is no violation of the inequalities in \Eqref{eq:QFI_QFIG_N}.

A sufficient condition for coherent feedback control advantage would be given by the following chain of inequalities,
\begin{align}
\sup_{\text{all strategies}}\frac{\QFI(\theta)_{\bar{\varrho}^{(N)}}}{N} &\overset{\text{(i)}}{\geq} \QFIG(\theta)_{\mathcal C} \nonumber \\ & \overset{\text{(ii)}}{>} \WYG(\theta)_{\mathcal C}\nonumber \\  &\overset{\text{(iii)}}{\geq} \sup_{\text{classical feedback-ctrl}}\frac{\QFI(\theta)_{\bar{\varrho}^{(N)}}}{N}.
\end{align}
In fact, that would imply the strongest result for finite $N$. This criterion relies on two assumptions together with the bounds we derived above:
\begin{itemize}
    \item[(i)] \Eqref{eq:QFI_QFIG_N2} established that, under classical feedback-control, $\QFIG(\theta)_{\mathcal C}\geq \QFI(\theta)_{\bar{\varrho}^{(N)}}/N$. Thus, the first inequality is the \emph{assumption} that there is a strategy that at least saturates this bound. This strategy may or may not use coherent feedback-control.
    \item[(ii)] The gap $\QFIG(\theta)_{\mathcal C}>\WYG(\theta)_{\mathcal C}$ is the key criterion for the classical vs coherent feedback control separation.
    \item[(iii)] Inequality~\Eqnref{eq:QFI_NWYG}. 
\end{itemize}
This criterion is particularly useful to establish asymptotic advantages, i.e. when the inequalities in \Eqnref{eq:QFI_QFIG_N2} are not violated for any finite $N$. Indeed, as we will see below, there are situations where only
\begin{equation}
\liminf_{N\to \infty}\sup_{\text{all strategies}}\frac{\QFI(\theta)_{\bar{\varrho}^{(N)}}}{N} \geq \QFIG(\theta)_{\mathcal C}.
\end{equation}

\subsection{Derivations previously omitted}

Finally, this part of the appendix provides the mathematical details omitted; in particular, here we derive Eqs.~\Eqnref{eq:first_decomposition}, \Eqnref{eq:g_bounds}, and \Eqnref{eq:continuation_channel_bound} in detail. \\

\paragraph{\bf a. Derivation of \Eqref{eq:first_decomposition}.}
Since the record $\omega$ is retained, the state at the cut takes the
form
\begin{equation}
\bar{\varrho}_{\theta}^{(k)}=\sum_{\omega\in\Omega}P_k(\omega\!\mid\!\theta)\,\ket{\omega}\bra{\omega}\otimes\varrho_{\omega\mid\theta}^{(k)}.
\end{equation}
After the continuation channel, the state before the final measurement is
\begin{align}
\bar{\varrho}_{\theta}^{(N)}&=\mathcal D_{\theta}^{(r)}\big(\bar{\varrho}_{\theta}^{(k)}\big)\nonumber\\ &=\sum_{\omega\in\Omega}P_k(\omega\!\mid\!\theta)\,\ket{\omega}\bra{\omega}\otimes\mathcal D_{\omega,\theta}^{(r)}\big(\varrho_{\omega\mid\theta}^{(k)}\big)\nonumber\\&=\sum_{\omega\in\Omega}P_k(\omega\!\mid\!\theta)\,\ket{\omega}\bra{\omega}\otimes\varrho_{\omega\mid\theta}^{(N)}.
\end{align}
This is a classical-quantum state for which the QFI decomposes as
\begin{equation}
\QFI(\theta)_{\bar{\varrho}^{(N)}}=\FI(\theta)_{P_k}+\sum_{\omega\in\Omega}P_k(\omega\!\mid\!\theta)\QFI(\theta)_{\varrho_{\omega}^{(N)}}.
\end{equation}

Differentiation of $\bar{\varrho}_{\theta}^{(N)}$ with respect to
$\theta$ gives
\begin{align}
\dot{\bar{\varrho}}_{\theta}^{(N)}&=\partial_{\theta}\left(\mathcal D_{\theta}^{(r)}\big(\bar{\varrho}_{\theta}^{(k)}\big)\right)\nonumber\\ &=\mathcal D_{\theta}^{(r)}\big(\dot{\bar{\varrho}}_{\theta}^{(k)}\big)+\dot{\mathcal D}_{\theta}^{(r)}\big(\bar{\varrho}_{\theta}^{(k)}\big).
\end{align}
Finally, substituting this equation into
\begin{equation}
\QFI(\theta)_{\bar{\varrho}^{(N)}}=g\big(\dot{\bar{\varrho}}_{\theta}^{(N)},\dot{\bar{\varrho}}_{\theta}^{(N)}\big)_{\bar{\varrho}_{\theta}^{(N)}}
\end{equation}
and using bilinearity and symmetry of $g$ yields
\Eqref{eq:first_decomposition}. \\

\paragraph{\bf b. Derivation of \Eqref{eq:first_inequality}.}
On the tangent space at a state $\varrho$, the SLD metric is a positive
semidefinite symmetric bilinear form. It therefore satisfies the
Cauchy--Schwarz inequality
\begin{equation}
\left|g(X,Y)_\varrho\right|\leq\sqrt{g(X,X)_\varrho \, g(Y,Y)_\varrho}.
\end{equation}
Applying this inequality to
\begin{equation}
X=\dot{\mathcal D}_{\theta}^{(r)}\big(\bar{\varrho}_{\theta}^{(k)}\big),\quad\text{and}\quad Y=\mathcal D_{\theta}^{(r)}\big(\dot{\bar{\varrho}}_{\theta}^{(k)}\big)
\end{equation}
gives
\begin{align}
&g\big(\dot{\mathcal D}_{\theta}^{(r)}(\bar{\varrho}_{\theta}^{(k)}),\mathcal D_{\theta}^{(r)}(\dot{\bar{\varrho}}_{\theta}^{(k)})\big)_{\bar{\varrho}_{\theta}^{(N)}}\nonumber \\ &\leq\sqrt{g\big(\dot{\mathcal D}_{\theta}^{(r)}(\bar{\varrho}_{\theta}^{(k)}),\dot{\mathcal D}_{\theta}^{(r)}(\bar{\varrho}_{\theta}^{(k)})\big)_{\bar{\varrho}_{\theta}^{(N)}}}\sqrt{g\big(\mathcal D_{\theta}^{(r)}(\dot{\bar{\varrho}}_{\theta}^{(k)}),\mathcal D_{\theta}^{(r)}(\dot{\bar{\varrho}}_{\theta}^{(k)})\big)_{\bar{\varrho}_{\theta}^{(N)}}}.
\end{align}
Consequently, the three terms on the right-hand side of
\Eqref{eq:first_decomposition} satisfy
\begin{align}
[\,\cdot\,]&\leq\Bigg(\sqrt{g\big(\mathcal D_{\theta}^{(r)}(\dot{\bar{\varrho}}_{\theta}^{(k)}),\mathcal D_{\theta}^{(r)}(\dot{\bar{\varrho}}_{\theta}^{(k)})\big)_{\bar{\varrho}_{\theta}^{(N)}}}\nonumber \\ &\qquad+\sqrt{g\big(\dot{\mathcal D}_{\theta}^{(r)}(\bar{\varrho}_{\theta}^{(k)}),\dot{\mathcal D}_{\theta}^{(r)}(\bar{\varrho}_{\theta}^{(k)})\big)_{\bar{\varrho}_{\theta}^{(N)}}}\Bigg)^2.
\end{align}
Substitution into \Eqref{eq:first_decomposition} proves
\Eqref{eq:first_inequality}. \\

\paragraph{\bf c. Derivation of \Eqref{eq:g_bounds}.} For the first inequality, fix the continuation channel at its value at $\theta$ and consider the auxiliary family
\begin{equation}
\tilde{\varrho}_{\theta,\phi}^{(N)}=\mathcal D_{\theta}^{(r)}\big(\bar{\varrho}_{\phi}^{(k)}\big).
\end{equation}
At $\phi=\theta$, one has
\begin{equation}
\tilde{\varrho}_{\theta,\phi=\theta}^{(N)}=\bar{\varrho}_{\theta}^{(N)},\qquad\text{and}\qquad\left.\partial_\phi\,\tilde{\varrho}_{\theta,\phi}^{(N)}\right|_{\phi=\theta}=\mathcal D_{\theta}^{(r)}\big(\dot{\bar{\varrho}}_{\theta}^{(k)}\big).
\end{equation}
It follows that
\begin{align}
&g\big(\mathcal D_{\theta}^{(r)}(\dot{\bar{\varrho}}_{\theta}^{(k)}),\mathcal D_{\theta}^{(r)}(\dot{\bar{\varrho}}_{\theta}^{(k)})\big)_{\bar{\varrho}_{\theta}^{(N)}}=\left.\QFI(\phi)_{\tilde{\varrho}_{\theta}^{(N)}}\right|_{\phi=\theta}.
\end{align}
Since $\mathcal D_{\theta}^{(r)}$ is fixed with respect to $\phi$,
monotonicity of the QFI under parameter-independent quantum channels gives
\begin{equation}
\left.\QFI(\phi)_{\tilde{\varrho}_{\theta}^{(N)}}\right|_{\phi=\theta}\leq\QFI(\theta)_{\bar{\varrho}^{(k)}}.
\end{equation}
This proves the first inequality in \Eqref{eq:g_bounds}. For the second inequality, fix the input state at its value at $\theta$
and consider
\begin{equation}
\hat{\varrho}_{\theta,\phi}^{(N)}=\mathcal D_{\phi}^{(r)}\big(\bar{\varrho}_{\theta}^{(k)}\big).
\end{equation}
At $\phi=\theta$, one has
\begin{equation}
\hat{\varrho}_{\theta,\phi=\theta}^{(N)}=\bar{\varrho}_{\theta}^{(N)},\quad\text{and}\quad\left.\partial_\phi\,\hat{\varrho}_{\theta,\phi}^{(N)}\right|_{\phi=\theta}=\dot{\mathcal D}_{\theta}^{(r)}\big(\bar{\varrho}_{\theta}^{(k)}\big).
\end{equation}
Consequently,
\begin{align}
g\big(\dot{\mathcal D}_{\theta}^{(r)}(\bar{\varrho}_{\theta}^{(k)}),\dot{\mathcal D}_{\theta}^{(r)}(\bar{\varrho}_{\theta}^{(k)})\big)_{\bar{\varrho}_{\theta}^{(N)}}=\left.\QFI(\phi)_{\hat{\varrho}_{\theta}^{(N)}}\right|_{\phi=\theta}.
\end{align}
The state $\bar{\varrho}_{\theta}^{(k)}$ is a particular fixed input to
the channel family $\mathcal D_{\phi}^{(r)}$. Since the extended channel
QFI is obtained by optimising over all fixed reference-assisted inputs,
\begin{equation}
\left.\QFI(\phi)_{\hat{\varrho}_{\theta}^{(N)}}\right|_{\phi=\theta}\leq\QFI(\theta)_{\mathcal D^{(r)}}.
\end{equation}
This proves the second inequality in \Eqref{eq:g_bounds}. \\

\paragraph{\bf d. Derivation of \Eqref{eq:continuation_channel_bound}.} Here we use the Bures angle between two quantum states~\cite{BC94},
\begin{equation}
b(\varrho,\sigma)=\arccos\,\tr\sqrt{\sqrt{\varrho}\sigma\sqrt{\varrho}},
\end{equation}
that is nothing but the arc-cosine of the fidelity. It satisfies the triangle inequality, and data-processing inequality: applying the same quantum operation to both states cannot increase their distance. Accordingly, we denote
\begin{equation}
\delta_\varepsilon(\theta)=\sup_{\text{States }\sigma}b\big((\mathcal C_\theta\otimes \mathrm{id}_A)(\sigma),(\mathcal C_{\theta+\varepsilon}\otimes \mathrm{id}_A)(\sigma)\big),
\end{equation}
the supremum taken over joint states $\sigma$ for the probe and an arbitrary ancilla $A$.

For a fixed input state for $\mathcal D_{\theta}^{(r)}$, introduce $r+1$ ``hybrid'' output states
\begin{equation}
\zeta_{\varepsilon}^{(0)},\zeta_{\varepsilon}^{(1)},\ldots,\zeta_{\varepsilon}^{(r)},
\end{equation}
where $\zeta_{\varepsilon}^{(\ell)}$ is obtained by inserting $\mathcal C_{\theta+\varepsilon}$ into the first $\ell$ slots of $\mathbf R^{(r)}$ and $\mathcal C_\theta$ into its remaining $r-\ell$ slots. Thus, $\zeta_{\varepsilon}^{(0)}$ and $\zeta_{\varepsilon}^{(r)}$ are, respectively, the outputs of $\mathcal D_{\theta}^{(r)}$ and $\mathcal D_{\theta+\varepsilon}^{(r)}$ on the chosen input.

By the triangle inequality for the Bures angle,
\begin{equation}
b\big(\zeta_{\varepsilon}^{(0)},\zeta_{\varepsilon}^{(r)}\big)\leq\sum_{\ell=1}^{r}b\big(\zeta_{\varepsilon}^{(\ell-1)},\zeta_{\varepsilon}^{(\ell)}\big).
\end{equation}
Two consecutive hybrid output states arise from channels that differ only
in the channel inserted into the $\ell$th slot. The state entering that
slot is the same in both cases, while all subsequent operations are also
the same. The definition of $\delta_\varepsilon(\theta)$ and
contractivity of the Bures angle under these common subsequent operations
therefore imply
\begin{equation}
b\big(\zeta_{\varepsilon}^{(\ell-1)},\zeta_{\varepsilon}^{(\ell)}\big)\leq\delta_\varepsilon(\theta),
\end{equation}
whence
\begin{equation}
b\big(\zeta_{\varepsilon}^{(0)},\zeta_{\varepsilon}^{(r)}\big)\leq r\,\delta_\varepsilon(\theta).
\end{equation}
Taking the supremum over all reference-assisted inputs and then taking
the corresponding local curvatures gives
\Eqref{eq:continuation_channel_bound}.

\Appsection{Qubit thermometer}
\label{app:qubit_thermometer}

Here we derive in details the bounds for thermometry with a qubit probe. The relevant parameter is the ratio between thermal fluctuations and the probe-qubit energy gap,
\begin{equation}
\vartheta=\beta\hbar\Delta.
\end{equation}
The encoding channel is the thermalisation map
\begin{equation}\label{eq:collisional_thermal_channel}
\mathcal C_\vartheta=\ee^{\tau_{0}\mathcal L_\vartheta},
\end{equation}
where
\begin{equation}
\mathcal L_\vartheta = \gamma(\bar n_\vartheta+1)\mathcal D[\sigma_-] + \gamma\bar n_\vartheta\mathcal D[\sigma_+],
\end{equation}
with $\bar n_\vartheta=(\ee^\vartheta-1)^{-1}$. In what follows, we set
\begin{subeqnarray}\label{eq:collisional_parameters}
z_\vartheta&=&(2\bar n_\vartheta+1)^{-1}=\tanh(\vartheta/2), \\ \Gamma_\vartheta
&=&(2\bar n_\vartheta+1)\,\gamma\tau_{0}, \\ \text{and}\quad\lambda_\vartheta &=& \ee^{-\Gamma_\vartheta}.
\end{subeqnarray}
Since $\Gamma_\vartheta = \gamma\tau_{0}/z_\vartheta$, their derivatives with respect to $\vartheta$ are
\begin{subeqnarray}\label{eq:collisional_derivatives}
\dot z_\vartheta &=&\mathrm{sech}^2(\vartheta/2)/2, \\ \text{and}\quad \dot\lambda_\vartheta &=&\gamma\tau_{0}\lambda_\vartheta\dot z_\vartheta/z_\vartheta^2.
\end{subeqnarray}
Using the convention $r_z=2\bra{g}\,\varrho\,\ket{g}-1$, the action of
$\mathcal C_\vartheta$ on the Bloch vector of the probe is
\begin{equation}\label{eq:collisional_bloch_action}
(r_x,r_y,r_z)\longmapsto\left(\sqrt{\lambda_\vartheta}\,r_x,\sqrt{\lambda_\vartheta}\,r_y,\lambda_\vartheta r_z+c_\vartheta\right),
\end{equation}
where
\begin{equation}\label{eq:collisional_displacement}
c_\vartheta = (1-\lambda_\vartheta)z_\vartheta
\qquad\text{and}\qquad
\dot c_\vartheta=(1-\lambda_\vartheta)\dot z_\vartheta -
\dot\lambda_\vartheta z_\vartheta.
\end{equation}
For a qubit state $\varrho=(\mathds 1+\boldsymbol r\cdot\boldsymbol\sigma)/2$ and tangent matrix $X=\boldsymbol v\cdot\boldsymbol\sigma/2$, where $\boldsymbol\sigma$ is the vector of Pauli matrices, the QFI metric takes the form
\begin{equation}\label{eq:bloch_QFI_metric}
g_{\boldsymbol r}(\boldsymbol v,\boldsymbol v)\equiv g(X,X)_\varrho=
\lvert\boldsymbol v\rvert^2+\frac{(\boldsymbol r\cdot\boldsymbol v)^2}{
1-\lvert\boldsymbol r\rvert^2}.
\end{equation}
When the channel is fixed, \Eqref{eq:collisional_bloch_action}
maps the tangent according to
\begin{equation}
(v_x,v_y,v_z)
\longmapsto\left(\sqrt{\lambda_\vartheta}\,v_x,\sqrt{\lambda_\vartheta}\,v_y,
\lambda_\vartheta v_z\right).
\end{equation}
In that follows we will derive the quantities needed to establish the classical vs coherent feedback-control gap as per \Obsref{obs:QFI_gain_bound}. Next, we derive the optimal adaptive strategy. \\

\paragraph{\bf a. Classical bound.} The following calculations consist of symbolic manipulations and can be easily checked with the help of {\sc Mathematica}. First, substitution into \Eqref{eq:bloch_QFI_metric} gives
\begin{equation}\label{eq:collisional_metric_contraction}
g\left(\mathcal C_\vartheta(X),\mathcal C_\vartheta(X)\right)_{\mathcal C_\vartheta(\varrho)}\leq\lambda_\vartheta g(X,X)_\varrho.
\end{equation}
To verify this inequality, notice that $\mathcal C_\vartheta$ is phase-covariant; i.e., it commutes with rotations around the $z$-axis in the Bloch sphere. Since the QFI metric is invariant under the same rotations, we may take $r_y=0$. The difference between the right- and left-hand sides of \Eqref{eq:collisional_metric_contraction} is then a quadratic form in $(v_x,v_y,v_z)$. The coefficient of $v_y^2$ and all cross terms containing $v_y$ vanish. The coefficient matrix acting on
$(v_x,v_z)$ is positive semidefinite because its upper-left entry is
\begin{equation}
\frac{\lambda_\vartheta r_x^2(1-\lambda_\vartheta)\left[1-z_\vartheta^2+\lambda_\vartheta(r_z-z_\vartheta)^2\right]}{\left(1-r_x^2-r_z^2\right)\left[1-\lambda_\vartheta r_x^2-\left(\lambda_\vartheta r_z+c_\vartheta\right)^2\right]}
\geq0,
\end{equation}
and the determinant of this $2\times2$ coefficient matrix is
\begin{equation}
\frac{\lambda_\vartheta^2r_x^2(1-\lambda_\vartheta)^2(1-z_\vartheta^2)}{\left(1-r_x^2-r_z^2\right)\left[1-\lambda_\vartheta r_x^2-\left(\lambda_\vartheta r_z+c_\vartheta\right)^2\right]}\geq0.
\end{equation}
This proves \Eqref{eq:collisional_metric_contraction} for full-rank
states; the boundary cases follow by continuity. Equality is obtained by choosing a state family whose tangent at the
point under consideration is $\boldsymbol v=(0,v_y,0)$. Indeed, its image is
$(0,\sqrt{\lambda_\vartheta}v_y,0)$, and hence the ratio between the
output and input metrics is exactly $\lambda_\vartheta$. Therefore,
\begin{equation}\label{eq:L_qubit_therm}
L(\mathcal C_\vartheta)=\lambda_\vartheta.
\end{equation}
To obtain $K(\mathcal C_\vartheta)$, first notice the input state in
its definition is independent of $\vartheta$; convexity of the QFI thus
implies that it is sufficient to optimise over pure input states. The
covariance of $\mathcal C_\vartheta$ under rotations about the $z$ axis
allows the Bloch vector of any such state to be written as $\boldsymbol r(z)=(\sqrt{1-z^2},0,z)$,
where $-1\leq z\leq1$. Let $\varrho(z)=(\mathds 1+\boldsymbol r(z)\cdot\boldsymbol\sigma)/2$ denote the corresponding input state. Its output Bloch vector and derivative with respect to $\vartheta$ are, respectively
\begin{equation*}
\left(\sqrt{\lambda_\vartheta}\sqrt{1-z^2},0,\lambda_\vartheta z+c_\vartheta
\right)\text{ and }\left(\frac{\dot\lambda_\vartheta}{2\sqrt{\lambda_\vartheta}}
\sqrt{1-z^2},0,\dot\lambda_\vartheta z+\dot c_\vartheta\right).
\end{equation*}
Substitution into \Eqref{eq:bloch_QFI_metric} gives
\begin{align}\label{eq:K_qubit_therm}
K(\mathcal C_\vartheta) &= \max_{-1\leq z\leq 1} g\left(\dot{\mathcal C}_\vartheta(\varrho(z)),\dot{\mathcal C}_\vartheta(\varrho(z))\right)_{\mathcal C_\vartheta(\varrho(z))}\nonumber \\
&=\max_{-1\leq z\leq 1}\frac{\dot\lambda_\vartheta^{\,2}}{4\lambda_\vartheta}(1-z^2)+\left(\dot\lambda_\vartheta z+\dot c_\vartheta\right)^2\nonumber \\ &\qquad\quad+\frac{\left[\displaystyle\frac{\dot\lambda_\vartheta}{2}(1-z^2)+\left(\lambda_\vartheta z+c_\vartheta\right)\left(\dot\lambda_\vartheta z+\dot c_\vartheta \right) \right]^2 }{ \displaystyle 1-\lambda_\vartheta(1-z^2)-\left(\lambda_\vartheta z+c_\vartheta \right)^2}.
\end{align}
Equations \Eqnref{eq:L_qubit_therm} and \Eqnref{eq:K_qubit_therm} give an upper bound on classical feedback-control strategies.\\

\paragraph{\bf b. Optimal adaptive strategy.} We now establish the optimal adaptive strategy. For this, we use the optimality criterion by Demkowicz-Dobrza\'{n}ski and Maccone~\cite{DM14}. Consider a Kraus representation for $\mathcal C_\vartheta$, 
\begin{equation}
\mathcal C_\vartheta = \sum_{\mu}\mathrm{Ad}_{K_{\mu}},
\end{equation}
where $\mathrm{Ad}_K(\cdot) = K\cdot K^\dagger$, and define 
\begin{equation}
\alpha = \sum_\mu \dot{K}_\mu^\dagger \dot{K}_\mu\quad\text{and}\quad\beta = \sum_\mu \dot{K}_\mu^\dagger K_\mu.
\end{equation}
The optimality criterion establishes that if $\beta=0$ then every adaptive protocol that invokes $\mathcal C_\vartheta$ $N$ times satisfies
\begin{equation}\label{eq:DDM}
\QFI(\vartheta)_{\varrho^{(N)}}\leq 4 N \|\alpha\|.
\end{equation}
In what follows, we use this criterion and establish the optimal strategy attaining this bound. For $\mathcal C_\vartheta$, a set of Kraus operators is
\begin{subeqnarray}
K_0 &=& \sqrt{p_\vartheta}\,\mathrm{diag}(1,\sqrt{\lambda_\vartheta}), \\ K_1 &=& \sqrt{q_\vartheta}\,\mathrm{diag}(\sqrt{\lambda_\vartheta},1),\\  K_2 &=& \sqrt{p_\vartheta(1-\lambda_\vartheta)}\,\ket{g}\bra{e}, \\ K_3 &=& \sqrt{q(1-\lambda_\vartheta)}\,\ket{e}\bra{g},
\end{subeqnarray}
where $p_\vartheta = (1+z_\vartheta)/2$ and $q_\vartheta = 1-p_\vartheta$ [\Eqref{eq:collisional_parameters}].

\begin{figure}
    \centering
    \includegraphics[width=1\linewidth]{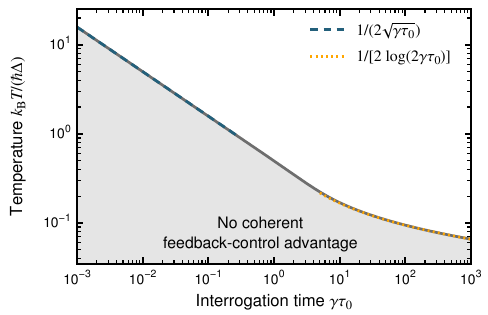}
    \caption{{\bf No coherent advantage at low temperatures} Exact region within which quantum memory provides no advantage for the qubit thermometer [\Eqref{eq:sqrt_to_log}].}
    \label{fig:thermal_boundary}
\end{figure}

The optimal adaptive strategy consists of entangling the probe qubit with another qubit, applying $\mathcal C_\vartheta$, and performing a joint measurement on both qubits. Everytime $\mathcal C_\vartheta$ is invoked, the joint state probe-memory is reset to the initial state, which is assumed to take the form
\begin{equation}
\ket{\psi_a} = \sqrt{a}\,\ket{g}\otimes \ket{0}+\sqrt{1-a}\,\ket{e}\otimes \ket{1},
\end{equation}
where $0\leq a\leq 1$ is to be optimised. The single-use QFI of the output system is
\begin{align}\label{eq:QFI1}
\QFI(\vartheta)_{\varrho^{(1)}}&=\frac{\dot{p_\vartheta}^2}{p_\vartheta q_\vartheta} + \frac{[a q_\vartheta + (1-a)p_\vartheta] \dot{\lambda_\vartheta}^2}{\lambda_\vartheta(1-\lambda_\vartheta)} \nonumber \\ &\quad- \frac{[\dot{p_\vartheta} \lambda + (1-2a)p_\vartheta q_\vartheta \dot{\lambda_\vartheta}]^2}{p_\vartheta q_\vartheta\lambda[a(p_\vartheta+q_\vartheta\lambda_\vartheta)+(1-a)(q_\vartheta+p_\vartheta\lambda_\vartheta)]}.
\end{align}
To prove optimality, we consider a parametrised family of Kraus representations for $\mathcal C_\theta$ (a similar trick is used in Ref.~\cite{DM14}),
\begin{equation}
\left(\begin{matrix}\widetilde{K}_0(\vartheta) \\ \widetilde{K}_1(\vartheta) \end{matrix}\right)= \left(\begin{matrix}\cos(\phi \vartheta) & \sin(\phi \vartheta) \\ -\sin(\phi \vartheta) & \cos(\phi \vartheta)\end{matrix}\right)\left(\begin{matrix}K_0(\vartheta)\\ K_1(\vartheta) \end{matrix}\right),
\end{equation}
which rotates $K_0$ and $K_1$ while keeping the other Kraus operators intact. Then,
\begin{equation}
\left(\begin{matrix} \dot{\widetilde{K}}_0\\ \dot{\widetilde{K}}_1 \end{matrix}\right) = \left(\begin{matrix}\cos(\phi \vartheta) & \sin(\phi \vartheta) \\ -\sin(\phi \vartheta) & \cos(\phi \vartheta)\end{matrix}\right)\left(\begin{matrix} \dot{K}_0 + \phi\,K_1\\ \dot{K}_1 - \phi\,K_0 \end{matrix}\right)
\end{equation}
One can thus check that $\beta = 0$ for all $\phi$ real and
\begin{equation}\label{eq:alpha_DDM}
\|\alpha\|=\inf_{\phi\in\mathbb R}\max\{\alpha_g(\phi),\alpha_e(\phi)\},
\end{equation}
where
\begin{subeqnarray}
\alpha_g(\phi) &=& \frac{\dot{p}_\vartheta^{2}}{4p_\vartheta q_\vartheta}+\frac{q_\vartheta\dot{\lambda}_\vartheta^{2}}{4\lambda_\vartheta(1-\lambda_\vartheta)}+\frac{\dot{p}_\vartheta\,\lambda_\vartheta-p_\vartheta q_\vartheta\dot{\lambda}_\vartheta}{\sqrt{p_\vartheta q_\vartheta\lambda_\vartheta}}\phi\nonumber \\ & & \,+(p_\vartheta+q_\vartheta\lambda_\vartheta)\phi^2,\\
\text{and}\quad\alpha_e(\phi) &=& \frac{\dot{p}_\vartheta^{2}}{4p_\vartheta q_\vartheta}+\frac{p_\vartheta\dot{\lambda}_\vartheta^{2}}{4\lambda_\vartheta(1-\lambda_\vartheta)}\,+\frac{\dot{p}_\vartheta\,\lambda_\vartheta+p_\vartheta\,q_\vartheta\dot{\lambda}_\vartheta}{\sqrt{p_\vartheta \,q_\vartheta \lambda_\vartheta}}\phi\nonumber \\ & &+(q_\vartheta+p_\vartheta\lambda_\vartheta)\phi^2.
\end{subeqnarray}
It is easy to check that indeed \Eqref{eq:alpha_DDM} coincides with \Eqref{eq:QFI1}, when optimised over $a$ and $\phi$ respectively, up to a factor of four [cf. \Eqref{eq:DDM}], thus proving its optimality. The optimal value is given by \Eqref{eq:alpha_DDM} with $a=a_{\rm opt}$,
\begin{equation}
a_{\rm opt} = \frac{1+2\sinh(\vartheta/2)/\Gamma_{\vartheta}-\tanh(\vartheta/4)\coth(\Gamma_\vartheta/2)}{2},
\end{equation}
or $a_{\rm opt}=1$ if the right-hand side exceeds one. Therefore, if
\begin{equation}
4\cosh^2(\vartheta/4)\geq \Gamma_{\vartheta}[\coth(\vartheta/4)+\coth(\Gamma_{\vartheta}/2)]
\end{equation}
or, by making the interrogation time explicit [\Eqref{eq:collisional_parameters}],
\begin{equation}
4\cosh^2(\vartheta/4)\geq\frac{\gamma\tau_0}{\tanh(\vartheta/2)}\left[\coth(\vartheta/4)+\coth\left(\frac{\gamma\tau_0}{2\tanh(\vartheta/2)}\right)\right].
\end{equation}
This defines a unique temperature boundary: at fixed $\gamma\tau_0>0$, the left-hand side increases with $\vartheta$, while the right-hand side decreases. Expanding the equality in the above equaiton gives
\begin{equation}\label{eq:sqrt_to_log}
\begin{cases}
k_{\rm B}T\lesssim \hbar \Delta/(2\sqrt{\gamma \tau_0})\quad &\text{for }\gamma \tau_0 \ll 1\\ k_{\rm B}T\lesssim\hbar \Delta/[2\log(2\gamma \tau_0)]\quad &\text{for }\gamma \tau_0 \gg 1
\end{cases},
\end{equation}
see \Figref{fig:thermal_boundary}

\Appsection{Phase estimation with dephasing}
\label{app:dephasing}

We consider a phase $\theta$ encoded in a qubit channel with a known, parameter-independent dephasing factor $0<\gamma<1$:
\begin{equation}\label{eq:dephasing_channel}
\mathcal C_\theta\!\left[\begin{pmatrix}a & b \\ b^* & c\end{pmatrix}\right]
=\begin{pmatrix}a & \gamma\ee^{\ii\theta}b \\ \gamma\ee^{-\ii\theta}b^* & c\end{pmatrix}.
\end{equation}
We express the known optimal asymptotic QFI per channel use in terms of the QFI gain:
\begin{equation}\label{eq:asymp_spinsqueezing}
\liminf_{N\to\infty}\sup_{\text{all strategies}}\frac{\QFI(\theta)_{\varrho^{(N)}}}{N}=\QFIG(\theta)_{\mathcal C},
\end{equation}
and prove the strict inequality
\begin{equation}\label{eq:dephasing_gain_gap}
\QFIG(\theta)_{\mathcal C}>\WYG(\theta)_{\mathcal C}.
\end{equation}
The classical-feedback bound \Eqref{eq:QFI_NWYG} then certifies an asymptotic coherent feedback-control advantage. All statements below hold for each fixed $0<\gamma<1$. \\

\paragraph{\bf a. Information and gains for a single channel use.} We define the channel WY information by replacing $\QFI$ with $\WY$ in \Eqref{eq:channel_QFI}. In both cases, the optimisation is taken over parameter-independent states of the probe $P$ and an arbitrary auxiliary system $A$, on which the channel does not act. It suffices to consider pure inputs: any mixed input can be obtained by tracing out part of a pure state on a larger auxiliary system, and this trace cannot increase either information measure. 

First, a generic bipartite pure input state can be written as
\begin{equation}
\ket{\Psi}=\sqrt{p}\,\ket{0}\otimes \ket{a}+\sqrt{1-p}\,\ket{1}\otimes\ket{b},
\end{equation}
where $0\leq p\leq1$, and $\ket{a}$ and $\ket{b}$ are normalised states of $A$ (not necessarily orthogonal), and denote $\Psi=\ket{\Psi}\bra{\Psi}$. The channel output $(\mathcal C_\theta\otimes\mathrm{id}_A)(\Psi)$ is supported on the span of the orthogonal vectors $\ket{0}\otimes\ket{a}$ and $\ket{1}\otimes\ket{b}$, so it can be represented by a $2\times2$ density matrix in that basis. Writing $u=2\sqrt{p(1-p)}$, its QFI and WY information are
\begin{subeqnarray}
\QFI(\theta)_{(\mathcal C\otimes\mathrm{id}_A)(\Psi)}&=&\gamma^2u^2,\\
\text{and}\qquad\WY(\theta)_{(\mathcal C\otimes\mathrm{id}_A)(\Psi)}&=&\frac{2\gamma^2u^2}{1+u\sqrt{1-\gamma^2}}.
\end{subeqnarray}
Both expressions increase with $u\in[0,1]$ and attain their maxima at $p=1/2$. Thus,
\begin{subeqnarray}\label{eq:dephasing_channel_informations}
\QFI(\theta)_{\mathcal C}&=&\gamma^2,\\
\text{and}\qquad\WY(\theta)_{\mathcal C}&=&2\Big(1-\sqrt{1-\gamma^2}\Big).
\end{subeqnarray}
Both maxima are attained by the probe state $\ket{+}\propto \ket{0}+\ket{1}$, without any auxiliary system.

For the gains defined in \Eqref{eq:QFIG_definition_app} and \Eqref{eq:WYG_definition_app}, the input states may depend on $\theta$. As in the qubit thermometer case, the channel of \Eqref{eq:dephasing_channel} is also phase covariant, i.e., commutes with rotations about the $z$-axis, and such rotations preserve both information measures. We can therefore evaluate the gains at $\theta=0$ and choose an input Bloch vector $\boldsymbol r=(r_\perp,0,r_z)$, with $r_\perp\geq0$. Let $\boldsymbol v=(v_x,v_y,v_z)$ be the derivative of the input Bloch vector with respect to $\theta$ at this point. The Bloch vector of the output state, $\boldsymbol{r}^\prime$, and its derivative $\boldsymbol{v}^\prime$ are
\begin{equation}
\boldsymbol{r}^\prime=(\gamma r_\perp,0,r_z),\quad
\text{and}\quad\boldsymbol{v}^\prime=(\gamma v_x,\gamma(v_y-r_\perp),v_z).
\end{equation}
For the QFI metric $g$ and the WY metric $h$ defined in \Appref{app:metrology_glossary}, the expressions for the input and output information contain no terms proportional to $v_xv_y$ or $v_yv_z$. Applying the dephasing channel with $\theta$ held fixed cannot increase either information measure. Thus, the contribution from $(v_x,v_z)$ to the gain is nonpositive and vanishes when $v_x=v_z=0$. The QFI gain at a fixed input is therefore obtained by maximising
\begin{equation}
\gamma^2(v_y-r_\perp)^2-v_y^2
\leq\frac{\gamma^2r_\perp^2}{1-\gamma^2},
\end{equation}
and equality holds at $v_y=-\gamma^2r_\perp/(1-\gamma^2)$. Taking $r_\perp=1$ and $r_z=0$ gives
\begin{equation}\label{eq:dephasing_QFIG}
\QFIG(\theta)_{\mathcal C}=\frac{\gamma^2}{1-\gamma^2}.
\end{equation}
To see that this value is attained by a differentiable input-state family, consider pure states with Bloch vectors
\begin{equation}
\boldsymbol r_\vartheta=(\cos(\omega\vartheta),\sin(\omega\vartheta),0).
\end{equation}
At $\vartheta=0$, the input Bloch vector is $(1,0,0)$ and its derivative is $(0,\omega,0)$. Choosing $\omega=-\gamma^2/(1-\gamma^2)$ therefore gives equality in the QFI-gain bound above.

For the WY metric, define
\begin{equation}
s_{\rm in}=\sqrt{1-r_\perp^2-r_z^2},\quad
\text{and}\quad s_{\rm out}=\sqrt{1-\gamma^2r_\perp^2-r_z^2}.
\end{equation}
When $v_x=v_z=0$, the input WY information is $2v_y^2/(1+s_{\rm in})$, obtained from \Eqref{eq:WY_information_app} by differentiating the square root of the input density matrix. Hence, putting $A=2\gamma^2/(1+s_{\rm out})$ and $B=2/(1+s_{\rm in})$, the maximal WY gain at this input equals
\begin{align}
\max_{v_y\in\mathbb R}\bigl[A(v_y-r_\perp)^2-Bv_y^2\bigr]
&=\frac{ABr_\perp^2}{B-A}\nonumber \\ &=\frac{2\gamma^2r_\perp^2}{1+s_{\rm out}-\gamma^2(1+s_{\rm in})}.
\end{align}
Here $B>A$, and the maximum occurs at $v_y=-Ar_\perp/(B-A)$. To optimise over the input, write
\begin{equation}
t=\sqrt{1-r_z^2},\quad
\text{and}\quad r_\perp =t\sqrt{1-z^2},
\end{equation}
where $0\leq t,z\leq1$, and set $s_\gamma(z)=\sqrt{1-\gamma^2+\gamma^2z^2}$. The maximal WY increase at $(t,z)$ is therefore
\begin{align}
\max_{v_y\in\mathbb R}\bigl[A(v_y-r_\perp)^2-Bv_y^2\bigr]=\frac{2\gamma^2t^2(1-z^2)}{1-\gamma^2+t[s_\gamma(z)-\gamma^2z]}.
\end{align}
For fixed $z$, this expression is nondecreasing in $t$, so the maximum is attained when $r_z=0$, or $t=1$. Then $z=\sqrt{1-|\boldsymbol r|^2}$, with $z=0$ for pure states and $z=1$ for the maximally mixed state. Simplifying the resulting expression gives
\begin{equation}\label{eq:dephasing_WYG}
\WYG(\theta)_{\mathcal C}
=\max_{0\leq z\leq1}\frac{2\gamma^2(1-z)}{1-\gamma^2}\,
\frac{z+s_\gamma(z)}{1+s_\gamma(z)}.
\end{equation}
For any input Bloch vector $(r_\perp,0,r_z)$, consider the family
\begin{equation}
\boldsymbol r_\vartheta=(r_\perp\cos(\omega\vartheta),r_\perp\sin(\omega\vartheta),r_z).
\end{equation}
These vectors describe valid states with the same eigenvalues as the input. At $\vartheta=0$, their derivative equals $(0,\omega r_\perp,0)$. Choosing $\omega=-A/(B-A)$ yields the maximising value $v_y=-Ar_\perp/(B-A)$, so the maximum is attained by a differentiable input-state family.

\begin{figure}
    \centering
    \includegraphics[width=1\linewidth]{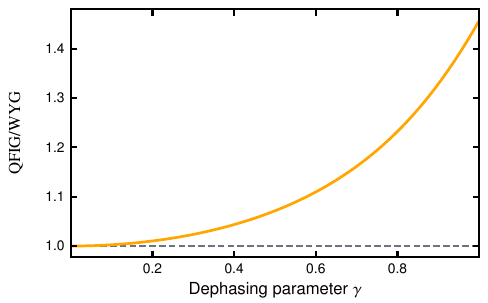}
    \caption{{\bf Advantage for phase-estimation with dephasing.} Ratio between $\QFIG$ and $\WYG$ for phase estimation with dephasing.}
    \label{fig:QFIG_WYG_dephasing}
\end{figure}

Finally, strict inequality between $\QFIG$ and $\WYG$ can be proved straightforwardly; see \Figref{fig:QFIG_WYG_dephasing}. \\

\paragraph{\bf b. Attaining the asymptotic bound.}
Spin-squeezed states of parallel probes are known to attain the optimal asymptotic QFI per channel use~\cite{UK01,DM14}. Below, we give an explicit sequence of Gaussian states attaining this bound in a parallel strategy.

\begin{rem}\it
We use this construction only to verify the attainability condition in \Obsref{obs:asymptotic_advantage}; it is \underline{not} the strategy used in our analysis of concrete protocols.
\end{rem}

Define the collective spin operators
\begin{equation}
J_\alpha=\frac{1}{2}\sum_{i=1}^N\sigma_\alpha^{(i)},
\end{equation}
where $\alpha=x,y,z$, and let $\ket{N/2,m}_z$ be the symmetric Dicke basis. Consider the standard Gaussian spin-squeezed family~[REF], here with width parameter $\sigma_N=N^{1/4}$:
\begin{align}
\ket{\phi_N}&=\frac{1}{\sqrt{Z_N}}\sum_{m=-N/2}^{N/2}\ee^{-m^2/(4\sqrt{N})}\ket{N/2,m}_z,
\end{align}
Here $Z_N$ is a normalisation constant, and $m$ runs in unit steps. The Gaussian distribution of $m$ determines the variance of $J_z$. To obtain the same variance for $J_y$, which we measure below, we rotate the state by $\pi/2$ about the $x$-axis:
\begin{equation}
\ket{\psi_N} = \ee^{-\ii\pi J_x/2}\ket{\phi_N}.
\end{equation}
These states satisfy
\begin{align}\label{eq:dephasing_squeezing_limits}
\frac{2\langle J_x\rangle_{\psi_N}}{N}\longrightarrow1,\quad
\text{and}\quad\mathrm{Var}(J_y)_{\psi_N}=\sqrt{N}[1+o(1)].
\end{align}
Indeed, to see this write $c_m=Z_N^{-1/2}\ee^{-m^2/(4\sqrt{N})}$ and notice that
\begin{equation}
\langle J_x\rangle_{\phi_N}=\sum_{m=-N/2}^{N/2-1}c_mc_{m+1}\sqrt{\left(\frac N2-m\right)\left(\frac N2+m+1\right)}.
\end{equation}
The Gaussian width is $\sim N^{1/4}$, so $\sum_m c_mc_{m+1}\to1$, while the square-root factor wihtin the sum, divided by $N/2$, approaches one for the values of $m$ with appreciable Gaussian weight. Thus, $2\langle J_x\rangle_{\phi_N}/N\to1$. The rotation leaves $\langle J_x\rangle$ unchanged and yields $\mathrm{Var}(J_y)_{\psi_N}=\mathrm{Var}(J_z)_{\phi_N}$. Finally, the Gaussian distribution of $m$ has variance $\sim\sqrt{N}[1+o(1)]$. Altogether, these proves \Eqref{eq:dephasing_squeezing_limits}.

Applying the channel independently to all probes yields
\begin{equation}\label{eq:dephasing_parallel_output}
\varrho_\theta^{(N)} = \mathcal C_\theta^{\otimes N}\left(\ket{\psi_N}\!\bra{\psi_N}\right).
\end{equation}
The derivative of $\langle J_y\rangle$ with respect to $\theta$ and the variance of $J_y$, both evaluated at $\theta=0$, are
\begin{subeqnarray}\label{eq:dephasing_moments}
\left.\partial_\theta\langle J_y\rangle_{\varrho_\theta^{(N)}}\right|_{\theta=0}
&=&-\gamma\langle J_x\rangle_{\psi_N},\\
\text{and}\quad\mathrm{Var}(J_y)_{\varrho_0^{(N)}}
&=&\gamma^2\mathrm{Var}(J_y)_{\psi_N}+\frac{N(1-\gamma^2)}{4}.
\end{subeqnarray}
Indeed, dephasing multiplies the expectation of each $\sigma_y^{(i)}$ by $\gamma$ and of each product $\sigma_y^{(i)}\sigma_y^{(j)}$ with $i\neq j$ by $\gamma^2$, while leaving $(\sigma_y^{(i)})^2=I$ unchanged. Denote the classical Fisher information for a measurement of $J_y$ by $\FI_{J_y}(\theta)_{\varrho^{(N)}}$. We then have
\begin{align}
\frac{\QFI(0)_{\varrho^{(N)}}}{N}
&\overset{\text{(i)}}{\geq}\frac{\FI_{J_y}(0)_{\varrho^{(N)}}}{N}\nonumber\\
&\overset{\text{(ii)}}{\geq}\frac{\left(\left.\partial_\theta\langle J_y\rangle_{\varrho_\theta^{(N)}}\right|_{\theta=0}\right)^2}{N\mathrm{Var}(J_y)_{\varrho_0^{(N)}}}\nonumber\\
&\overset{\text{(iii)}}{=}\frac{\gamma^2\left(2\langle J_x\rangle_{\psi_N}/N\right)^2}{1-\gamma^2+4\gamma^2\mathrm{Var}(J_y)_{\psi_N}/N}.
\end{align}
Step (i) follows from \Eqref{eq:QFI_app}, since measuring $J_y$ is one of the allowed measurements. Step (ii) uses $(\partial_\theta\langle J_y\rangle)^2\leq\mathrm{Var}(J_y)\,\FI_{J_y}$, which follows from the Cauchy--Schwarz inequality for the measurement probabilities. Step (iii) substitutes \Eqref{eq:dephasing_moments}.
Using \Eqref{eq:dephasing_squeezing_limits}, we obtain
\begin{equation}
\liminf_{N\to\infty}\frac{\QFI(0)_{\varrho^{(N)}}}{N}
\geq\frac{\gamma^2}{1-\gamma^2}.
\end{equation}
Since $\varrho_\theta^{(N)}=\ee^{\ii\theta J_z}\varrho_0^{(N)}\ee^{-\ii\theta J_z}$, the QFI is independent of $\theta$; in other words, the above formula holds for every $\theta$.

\Appsection{Flagged loss channel}
\label{app:flagged_loss}

Here we analyse the flagged loss channel,
\begin{align}\label{eq:flagged_loss_channel}
\mathcal C_\theta(\cdot)&=(1-\epsilon)\ket{\texttt{detec.}}\!\bra{\texttt{detec.}}\otimes U_\theta\cdot U_\theta^\dagger\nonumber\\ &\quad+\epsilon\ket{\texttt{loss}}\!\bra{\texttt{loss}}\otimes\Delta_X(\cdot),
\end{align}
where $U_\theta=\ee^{-\ii\theta\sigma_x/2}$, $\Delta_X(\cdot)=(\cdot+\sigma_x\cdot\sigma_x)/2$, and $0<\epsilon<1$. \\

\paragraph{\bf a. One-use bound.} We first use the data-processing inequality for QFI. By \Eqref{eq:QFI_app}, a measurement after a $\theta$-independent channel is a particular POVM on its input. Maximising over input POVMs therefore gives an input QFI at least as large as the output QFI.

Consider a channel $\mathcal T$ in its Kraus form $\mathcal T(\cdot)=\sum_{\omega}K_\omega\cdot K_\omega^\dagger$. Now consider a protocol that stores $\omega$ in the memory. A pure input gives a conditional state vector $\propto K_\omega\ket{\psi_\theta}$. Since averaging over $\omega$ recovers $\mathcal T$, including this outcome cannot reduce QFI. A mixed initial state can likewise be prepared as an ensemble of pure states with its preparation label stored. After loss, an X-Pauli measurement reads the already diagonal probe and leaves pure conditional states. All in all, we can treat pure inputs for each previous outcome and combine their QFIs using \Eqref{eq:first_decomposition}.

First, write a pure probe--auxiliary input as
\begin{equation}\label{eq:flagged_loss_pure_input}
\begin{aligned} \ket{\psi_\theta} &=\sqrt{p_\theta}\ket{+}\ket{\phi_{+,\theta}}+\ee^{\ii\varphi_\theta}\sqrt{1-p_\theta}\ket{-}\ket{\phi_{-,\theta}}, \end{aligned}
\end{equation}
where $\sigma_x\ket{\pm}=\pm\ket{\pm}$ and the auxiliary states are normalised. Choose phases so that $\langle\phi_\pm|\dot\phi_\pm\rangle=0$, and define
\begin{equation}\label{eq:flagged_loss_phase_information}
r=2\sqrt{p(1-p)}\,|\dot\varphi|.
\end{equation}
The pure-state QFI takes the form
\begin{align}\label{eq:flagged_loss_input_qfi}
\QFI(0)_\psi &=4\bigl(\langle\dot\psi|\dot\psi\rangle -|\langle\psi|\dot\psi\rangle|^2\bigr)\nonumber\\ &=\frac{\dot p^2}{p(1-p)} +4p\langle\dot\phi_+|\dot\phi_+\rangle\nonumber\\ &\quad+4(1-p)\langle\dot\phi_-|\dot\phi_-\rangle+r^2.
\end{align}
In particular, $0\leq r\leq\sqrt{\QFI(0)_\psi}$. Next, denote the conditional output states on loss and detection by $\varrho_{L,\theta}$ and $\varrho_{D,\theta}$, respectively. It is easy to see that loss removes the relative phase in \Eqref{eq:flagged_loss_pure_input}, leaving two orthogonal blocks with probabilities $p_\theta$ and $1-p_\theta$. Applying \Eqref{eq:first_decomposition} to these blocks gives exactly the first three terms in \Eqref{eq:flagged_loss_input_qfi}:
\begin{equation}\label{eq:flagged_loss_dephased_information}
\QFI(0)_{\varrho_L}=\QFI(0)_\psi-r^2.
\end{equation}
Detection changes the relative phase from $\varphi_\theta$ to $\varphi_\theta+\theta$, whence
\begin{align}\label{eq:flagged_loss_detected_information}
\QFI(0)_{\varrho_D} &=\QFI(0)_\psi+4p(1-p)(1+2\dot\varphi)\nonumber\\ &\overset{\text{(i)}}{\leq}\QFI(0)_\psi+4p(1-p)\nonumber\\ &\qquad+4\sqrt{p(1-p)}\,r\nonumber\\ &\overset{\text{(ii)}}{\leq}\QFI(0)_\psi+1+2r.
\end{align}
Step (i) uses $|\dot\varphi|=r/[2\sqrt{p(1-p)}]$ and step (ii) $4p(1-p)\leq1$. For $p=0$ or $1$, the channel adds only a global phase to the first derivative on detection, while data processing inequality bounds the loss QFI by the input QFI. The following inequality therefore also holds at these endpoints with $r=0$:
\begin{align}\label{eq:flagged_loss_one_use_gain}
&(1-\epsilon)\QFI(0)_{\varrho_D} +\epsilon\QFI(0)_{\varrho_L}-\QFI(0)_\psi\nonumber\\ &\quad\leq(1-\epsilon)(1+2r)-\epsilon r^2\nonumber\\ &\quad=\frac{1-\epsilon}{\epsilon} -\epsilon\left(r-\frac{1-\epsilon}{\epsilon}\right)^2 \leq\frac{1-\epsilon}{\epsilon}.
\end{align}
Since the flag probabilities are $\theta$-independent, \Eqref{eq:first_decomposition} identifies \Eqref{eq:flagged_loss_one_use_gain} as a bound on the increase in QFI for each previous record. Averaging over those records preserves the bound; the following control cannot increase QFI as otherwise it would violate the data processing inequality for the QFI. For the complete output after $k$ uses, this gives
\begin{equation}\label{eq:flagged_loss_iteration}
\QFI(0)_{\bar{\varrho}^{(k)}} \leq\QFI(0)_{\bar{\varrho}^{(k-1)}}+\frac{1-\epsilon}{\epsilon}.
\end{equation}
Summing over $k$, $1\leq k\leq N$, with initially zero QFI, one finally obtains
\begin{equation}\label{eq:flagged_loss_quantum_bound}
\QFI(0)_{\bar{\varrho}^{(N)}}\leq N\frac{1-\epsilon}{\epsilon}.
\end{equation}
This is a general bound. It does not provide a recipe do generate a feedback-control protocol. This is done below. \\

\paragraph{\bf b. Classical feedback.} Under classical feedback-control assumption, only the probe passes uninterrogated from one channel use to the next. After loss, its eigenvectors $\ket{\pm}$ are independent of $\theta$; indeed, only their probabilities depend on $\theta$. A X-Pauli measurement therefore preserves the entire QFI as CFI, while each resulting probe state has no QFI at all.

For a pure input, choose a phase for which $\langle\psi|\dot\psi\rangle=0$. Then \Eqref{eq:flagged_loss_input_qfi} gives $\|\ket{\dot\psi}\|=\sqrt{\QFI(0)_\psi}/2$. A unitary can map $\ket{\psi}$ to $\ket{0}$ and its orthogonal derivative to a multiple of $\ket{1}$. Because the phase of this multiple is unrestricted, we can choose the following state and derivative for any $0\leq r\leq\sqrt{\QFI(0)_\psi}$:
\begin{subeqnarray}\label{eq:flagged_loss_classical_input}
\ket{\psi}&=&\ket{0},\\ \text{and}\qquad\ket{\dot\psi} &=&\frac{\sqrt{\QFI(0)_\psi-r^2}-\ii r}{2}\ket{1}.
\end{subeqnarray}
Detection adds $-\ii\ket{1}/2$ to this derivative, thus equality in \Eqref{eq:flagged_loss_detected_information}. On loss, the X-Pauli probabilities satisfy
\begin{equation}\label{eq:flagged_loss_classical_probabilities}
p_\pm=\frac12,\quad\text{and}\quad \dot p_\pm=\pm\frac{\sqrt{\QFI(0)_\psi-r^2}}{2}.
\end{equation}
Their CFI is $\QFI(0)_\psi-r^2$ by \Eqref{eq:CFI_app}; the measured probe can then be reset to $\ket{0}$.

For $n$ uses remaining, define
\begin{equation}
W_0\bigl(\QFI(0)_\psi\bigr)=\QFI(0)_\psi,
\end{equation}
and also
\begin{align}\label{eq:flagged_loss_classical_recursion}
&W_n\bigl(\QFI(0)_\psi\bigr) \nonumber \\ &=\max_{0\leq r\leq\sqrt{\QFI(0)_\psi}}\Bigl\{(1-\epsilon)W_{n-1}\bigl(\QFI(0)_\psi+1+2r\bigr)\nonumber \\ &\qquad\qquad\qquad+\epsilon\bigl[\QFI(0)_\psi-r^2+W_{n-1}(0)\bigr]\Bigr\}
\end{align}
These values are achievable: detection leaves the increased QFI in the probe, while loss records $\QFI(0)_\psi-r^2$ as CFI and restarts with no quantum QFI at all. Previously recorded CFI is excluded from $W_n$.

To prove optimality over all controls, first establish by induction that $W_n$ is concave and
\begin{equation}\label{eq:flagged_loss_value_shift}
W_n\bigl(\QFI(0)_\psi+\delta\bigr) \geq W_n\bigl(\QFI(0)_\psi\bigr)+\delta.
\end{equation}
Both statements hold for $W_0$. If they hold for $W_{n-1}$, the expression maximised in \Eqref{eq:flagged_loss_classical_recursion} is jointly concave in the input QFI and $r$ on the convex domain $r^2\leq\QFI(0)_\psi$. Maximising over $r$ preserves concavity. Increasing the input QFI by $\delta$ at fixed $r$ increases the detection term by at least $(1-\epsilon)\delta$ and the loss term by $\epsilon\delta$. Their sum proves \Eqref{eq:flagged_loss_value_shift}, which also implies monotonicity.

Now consider an additional measurement with probabilities $q_\omega(\theta)$ and pure conditional states $\psi_{\omega,\theta}$. Data processing inequaltiy and \Eqref{eq:first_decomposition} produce
\begin{equation}\label{eq:flagged_loss_measurement_qfi}
\FI(0)_q+\sum_{\omega}q_\omega(0)\QFI(0)_{\psi_\omega}\leq\QFI(0)_\psi.
\end{equation}
Its best continuation is bounded by
\begin{align}\label{eq:flagged_loss_instrument_bound}
&\FI(0)_q+\sum_{\omega}q_\omega(0)W_n\bigl(\QFI(0)_{\psi_\omega}\bigr)\nonumber\\ &\overset{\text{(i)}}{\leq}\FI(0)_q +W_n\!\left(\sum_{\omega}q_\omega(0)\QFI(0)_{\psi_\omega}\right)\nonumber\\ &\overset{\text{(ii)}}{\leq}\FI(0)_q +W_n\bigl(\QFI(0)_\psi-\FI(0)_q\bigr)\nonumber\\ &\overset{\text{(iii)}}{\leq}W_n\bigl(\QFI(0)_\psi\bigr).
\end{align}
Steps (i), (ii), and (iii) use concavity, monotonicity together with \Eqref{eq:flagged_loss_measurement_qfi}, and \Eqref{eq:flagged_loss_value_shift}, respectively. Hence no additional measurement improves the recursion, and $W_N(0)$ is the optimal classical-feedback QFI.

Set $r_*=(1-\epsilon)/\epsilon$. For $\QFI(0)_\psi\geq r_*^2$, induction shows that $W_n(\QFI(0)_\psi)-\QFI(0)_\psi$ is constant. Indeed, since the detected QFI remains above $r_*^2$, the induction hypothesis reduces the dependence on $r$ to $2(1-\epsilon)r-\epsilon r^2$. Its maximum is at the allowed value $r_*$, and the resulting value differs from the input QFI by a constant, completing the induction. Below $r_*^2$, increasing $r$ from $r_1$ to $r_2$ improves the expression in \Eqref{eq:flagged_loss_classical_recursion} by at least
\begin{equation}
(r_2-r_1)\bigl[2(1-\epsilon)-\epsilon(r_1+r_2)\bigr]>0,
\end{equation}
for $0\leq r_1<r_2\leq\sqrt{\QFI(0)_\psi}<r_*$, by \Eqref{eq:flagged_loss_value_shift}. Therefore the optimal choice is
\begin{equation}\label{eq:flagged_loss_optimal_control}
r=\min\Big\{\sqrt{\QFI(0)_\psi},r_*\Big\}.
\end{equation}

Let $m=\lceil r_*\rceil$. After a loss the conditional QFI is zero. Below $r_*^2$, detection changes it to $(\sqrt{\QFI(0)_\psi}+1)^2$; hence $j<m$ consecutive detections give $\QFI(0)_\psi=j^2$. The expected total QFI gain is then $(1-\epsilon)(j+1)^2-j^2$. After $m$ detections, the choice $r=r_*$ gives expected gain $r_*$ until the next loss.

For $j<k$, the probability of $j$ detections immediately following the last loss before use $k+1$ is $\epsilon(1-\epsilon)^j$. The remaining possibility, no loss in the first $k$ uses, has probability $(1-\epsilon)^k\to0$. The bounded expected gains therefore converge to their geometric average. Summing over uses and applying \Eqref{eq:asymptotic_QFI_rates} gives
\begin{align}\label{eq:flagged_loss_classical_rate}
\mathcal R_{\mathrm{cl}}(0) &=\epsilon\sum_{j=0}^{m-1}(1-\epsilon)^j \bigl[(1-\epsilon)(j+1)^2-j^2\bigr]\nonumber\\ &\quad+(1-\epsilon)^m r_*\nonumber\\ &=(1-\epsilon)^m\left(\epsilon m^2+\frac{1-\epsilon}{\epsilon}\right).
\end{align}
Shifting the summation index cancels all terms but $\epsilon m^2(1-\epsilon)^m$. \\

\paragraph{\bf c. Coherent feedback.} For coherent feedback, we consider a single auxilliary qubit; as we will see it suffices. 

In probe--auxiliary order, use
\begin{equation}\label{eq:flagged_loss_auxiliary_input}
\ket{\psi}=\ket{00},\quad\text{and}\quad \ket{\dot\psi}=-\frac{\ii\sqrt{\QFI(0)_\psi}}{2}\ket{01}.
\end{equation}
A unitary leaving $\ket{00}$ fixed can map the derivative to
\begin{equation}\label{eq:flagged_loss_auxiliary_control}
\ket{\dot\psi}=-\frac{\ii}{2} \left[r\ket{10}+\sqrt{\QFI(0)_\psi-r^2}\ket{01}\right].
\end{equation}
The two derivative vectors have equal norm and are orthogonal to $\ket{00}$. When they are non-zero, extend their normalised versions to orthonormal bases of the orthogonal subspace; mapping one basis to the other constructs the required unitary. If both derivatives vanish, the identity suffices. Only the state and derivative at zero need to be matched, since they determine QFI through \Eqref{eq:QFI_g}.

Detection adds $-\ii\ket{10}/2$, giving $\QFI(0)_{\varrho_D}=\QFI(0)_\psi+1+2r$. A second unitary, constructed in the same way, restores \Eqref{eq:flagged_loss_auxiliary_input} with the increased QFI.

After loss, an X-Pauli measurement has $p_\pm=1/2$ and $\dot p_\pm=0$: the two unnormalised auxilliary state vectors are $\ket{0}/\sqrt{2}$. Normalising them gives
\begin{subeqnarray}\label{eq:flagged_loss_auxiliary_after_loss}
\ket{\psi_{A,\pm}}&=&\ket{0},\\ \text{and}\quad\ket{\dot\psi_{A,\pm}} &=&-\frac{\ii}{2} \left[\pm r\ket{0}+\sqrt{\QFI(0)_\psi-r^2}\ket{1}\right]. 
\end{subeqnarray}
The term along $\ket{0}$ changes only the global phase; \Eqref{eq:flagged_loss_input_qfi} therefore gives $\QFI(0)_{\psi_{A,\pm}}=\QFI(0)_\psi-r^2$. Resetting the measured probe to $\ket{0}$ recovers \Eqref{eq:flagged_loss_auxiliary_input}, up to this phase, without removing information from the auxiliary system.

Let $\psi^{(k)}$ be the conditional probe--auxiliary state after $k$ uses, and let $\omega_k$ denote the preceding outcomes. Choose
\begin{equation}
r_k=\min\left\{\sqrt{\QFI(0)_{\psi^{(k)}}},r_*\right\}, \quad\text{and}\quad \QFI(0)_{\psi^{(0)}}=0,
\end{equation}
and define $\Delta\QFI_k=\QFI(0)_{\psi^{(k+1)}}-\QFI(0)_{\psi^{(k)}}$. The changes are $1+2r_k$ on detection and $-r_k^2$ on loss. Hence
\begin{equation}\label{eq:flagged_loss_auxiliary_increment}
\begin{aligned} \mathbb E[\Delta\QFI_k\mid \omega_k] &=r_*-\epsilon\left(r_*-\sqrt{\QFI(0)_{\psi^{(k)}}}\right)_+^2\\ &\geq1-\epsilon, \end{aligned}
\end{equation}
where $(u)_+=\max\{u,0\}$. To control the probability of remaining below $r_*^2$, define
\begin{equation}\label{eq:flagged_loss_fluctuations}
Z_k=\sum_{\ell=0}^{k-1} \bigl(\Delta\QFI_\ell-\mathbb E[\Delta\QFI_\ell\mid \omega_\ell]\bigr).
\end{equation}
Each term have zero mean conditional on all earlier outcomes, and thus all cross terms have zero average. Since the two possible increments differ by $(1+r_\ell)^2$, their conditional variance equals $\epsilon(1-\epsilon)(1+r_\ell)^4$. Using $r_\ell\leq r_*$ gives
\begin{equation}\label{eq:flagged_loss_variance_bound}
\mathbb E[Z_k^2]\leq k\epsilon(1-\epsilon)(1+r_*)^4.
\end{equation}
Also, summing \Eqref{eq:flagged_loss_auxiliary_increment} gives $\QFI(0)_{\psi^{(k)}}\geq(1-\epsilon)k+Z_k$. Invoke Chebyshev to obtain
\begin{align}\label{eq:flagged_loss_threshold_probability}
\Pr\bigl[\QFI(0)_{\psi^{(k)}}<r_*^2\bigr] &\leq\frac{\mathbb E[Z_k^2]}{\bigl[(1-\epsilon)k-r_*^2\bigr]^2}\nonumber\\ &=\mathcal O(k^{-1}), 
\end{align}
for $(1-\epsilon)k>r_*^2$. Consequently,
\begin{equation}\label{eq:flagged_loss_drift_limit}
0\leq r_*-\mathbb E[\Delta\QFI_k] \leq\epsilon r_*^2 \Pr\bigl[\QFI(0)_{\psi^{(k)}}<r_*^2\bigr]\to 0.
\end{equation}
Summing these mean increments gives $\mathbb E[\QFI(0)_{\psi^{(N)}}]/N\to r_*$. Each flag probability is $\theta$-independent, and each recorded X-Pauli outcome has zero probability derivative at zero. Every complete record therefore has zero CFI. By \Eqref{eq:first_decomposition}, the final QFI is exactly $\mathbb E[\QFI(0)_{\psi^{(N)}}]$. Combining this limit with \Eqref{eq:flagged_loss_quantum_bound} proves
\begin{equation}\label{eq:flagged_loss_coherent_rate}
\mathcal R_{\mathrm{coh}}(0)=\frac{1-\epsilon}{\epsilon}.
\end{equation}

For optimal classical feedback, a loss makes the next conditional input QFI zero. The expected gain in that use is $1-\epsilon<r_*$. These uses have limiting frequency $\epsilon>0$, whereas every other expected gain is at most $r_*$. Thus $\mathcal R_{\mathrm{cl}}(0)<\mathcal R_{\mathrm{coh}}(0)$ for every $0<\epsilon<1$.

\newpage
\textrm{ }
\newpage
\end{document}